\documentclass[%
 reprint,
 nofootinbib,
 amsmath,amssymb,
 aps, prx
]{revtex4-2}
\usepackage[utf8]{inputenc}
\usepackage[dvipsnames]{xcolor}
\usepackage{graphicx}
\usepackage{booktabs}
\usepackage{natbib}
\usepackage{subcaption}
\usepackage{amsmath}
\usepackage{amssymb}
\usepackage{dcolumn}
\usepackage{orcidlink}
\usepackage{bm}
\usepackage{physics}
\usepackage{tikz}
\usetikzlibrary{arrows.meta,positioning,shapes.geometric}
\definecolor{colorLink}{rgb}{0.9,0,0} %
\definecolor{colorCite}{rgb}{0,0.7,0} %
\definecolor{colorURL} {rgb}{0,0,0.8} %
\hypersetup{colorlinks=true,linktocpage=true,linkcolor=colorLink,citecolor=colorCite,urlcolor=colorURL}

\providecommand{\mnras}{MNRAS}%

\newcommand{\suppression}{\mathcal{S}(k)}

\newcommand{\diag}{\mathrm{diag}}
\newcommand{\fcosmic}{f_\mathrm{b,\,cosmic}}
\begin{document}

\title{Bayesian Agentic Equation Discovery for Marginalizing over \\ Uncertain Subgrid Physics}

\author{Chinmay Ambasht\,\orcidlink{0009-0005-3928-3807}}
\email{ambashtchinmay@utexas.edu}
\affiliation{Department of Physics, University of Texas at Austin, Austin, TX 78712, USA}
\author{Digvijay Wadekar\,\orcidlink{0000-0002-2544-7533}}
\email{jay.wadekar@utexas.edu}
\affiliation{Department of Physics, University of Texas at Austin, Austin, TX 78712, USA}
\affiliation{Oden Institute for Computational Engineering and Sciences, University of Texas at Austin, Austin, TX 78712, USA}
\author{Shivam Pandey\,\orcidlink{0000-0001-5780-637X}}
\email{shivampcosmo@arizona.edu}
\affiliation{Department of Astronomy/Steward Observatory, University of Arizona, 933 North Cherry Avenue, Tucson, AZ 85721, USA}

\date{\today}

\begin{abstract}
Scientific inference often relies on simulators that make different assumptions about uncertain small-scale (subgrid) physics, so none can be treated as ground truth.
A model of their outputs must capture their shared behavior and quantify the uncertainty arising from their differences.
We jointly discover compact analytic equations and identify which coefficients must vary across simulators.
We use an LLM agent to propose and refine equations that satisfy physical constraints and depend only on observable inputs.
We fit each equation with a hierarchical empirical Bayesian model that separates shared from simulator-dependent coefficients, and rank the equations by held-out predictive evidence, which penalizes unnecessary coefficient variation.
We demonstrate this approach on the baryonic effects on the cosmological matter power spectrum, where uncertain subgrid prescriptions produce substantial disagreement between hydrodynamical simulations.
Across four CAMELS simulation suites, we find equations that depend on the physically motivated halo baryon deficit and require two simulator-dependent coefficients.
On held-out simulation suites, fitting the two simulator-dependent coefficients under the learned prior reduces the loss sevenfold, outperforming black-box ML models such as random forests that lack an analogous adaptation mechanism.
The top equation outranks symbolic regression outputs in held-out evidence, and a toy halo model reproduces each of its terms within the LSST Y10 error in at least 94\% of held-out boxes.
The discovered equations and their coefficient prior provide an interpretable way to marginalize over uncertain subgrid physics in simulation-based inference.
\end{abstract}

\maketitle

\section{Introduction}\label{sec:introduction}

Over the past decade, astrophysical surveys have delivered increasingly precise measurements~\citep{Planck_2020,Gaia_DR3_2023,DES_Y3_2022,DESI_2025}. Simulation-based inference plays a central role in interpreting these measurements~\citep{Cranmer_2020,Alsing_2019,Jeffrey_2021}.
Applications range from developing theoretical models to solving inverse problems.
Simulation-based inference also has applications in materials science and climate modeling~\citep{Butler_2018,Rasp_2018,Schneider_2017}.
Simulations use subgrid prescriptions to model physical processes below their resolution scale. These prescriptions are often set by modeling choices rather than by first principles (aside from a few exceptions, such as numerical relativity)~\citep{Astrid, EAGLE, TNG, SIMBA}.
Sensitivity to such choices is a leading limitation of simulation-based inference. This limitation is often called the ``sim-to-real gap.'' Ideally, inference from observations should be insensitive to the choice of subgrid model.
In machine-learning terms, each simulator is a source domain, and transfer to a new one is a multi-source domain generalization problem~\citep{Arjovsky_2019,Gulrajani_2021}. 
When fitting observations, we must also propagate residual domain differences as uncertainty: pooling simulators in a black-box model can hide this uncertainty, while trusting a single simulator can bias the result. 
Upcoming surveys and future data releases (e.g., Gaia~\citep{Gaia_2016}, Euclid~\citep{Euclid_2025}, the Subaru Prime Focus Spectrograph (PFS)~\citep{Takada_2014}, the Vera C. Rubin Observatory Legacy Survey of Space and Time (LSST)~\citep{Ivezic_2019}, the Nancy Grace Roman Space Telescope~\citep{Akeson_2019}, and the Simons Observatory~\citep{SO_2019}) will reduce observational uncertainties until they become comparable to the modeling uncertainties that arise from this sim-to-real gap~\citep{Semboloni_2011,Huang_2019,Chisari_2019}. 
Reducing this modeling uncertainty therefore matters for any related astrophysical analysis. 

A common response to this problem is to build ensembles of simulations with varying subgrid models. How can we describe what these simulators share and marginalize over their differences when fitting data?
Compact analytic models whose inputs are observable, such as the halo baryon fraction, are easier to compare with real data than models of latent subgrid parameters, whose meaning differs from one simulator to another. 
A low-dimensional model of observables can remain interpretable and robust when applied to a new simulator.

Here, we introduce an approach that discovers compact analytic equations and identifies which of their coefficients must vary across simulators.
A large-language-model (LLM) agent proposes equations under physical constraints, using only observable inputs. 
Program search guided by LLMs has already found new mathematical constructions~\citep{Romera_Paredes_2024} and scientific equations~\citep{Shojaee_2025,Zhou:2026zsj}, and has improved cosmological algorithms, including an effective model of baryonic physics in $N$-body simulations, by optimizing the free parameters of each candidate rather than inferring their distribution~\citep{Li:2026dhl}. 
LLM agents have built interpretable surrogate models from simulations~\citep{Islam_2026,Islam:2026iin}. Agents are also increasingly used and benchmarked across scientific research~\citep{Villaescusa-Navarro:2025vdm,Chung_2025,Islam:2026ona,Islam:2026snj}. 
A hierarchical (empirical) Bayesian model then separates shared from simulator-dependent coefficients, and the held-out predictive evidence ranks the equations while penalizing unnecessary variation of the coefficients.

We demonstrate this approach by modeling the effect of baryonic feedback on the matter power spectrum.
We use this problem as a worked example of a general framework, which finds one joint equation that accounts for several discrepant simulators with the fewest marginalized coefficients; its scoring pipeline also applies to equations from other discovery techniques, such as symbolic regression.
In Sec.~\ref{sec:theoretical_motivation}, we motivate marginalizing over uncertain subgrid physics with two astrophysical examples.
In Sec.~\ref{subsec:baryonic_effects}, we discuss how to model nonlinear baryonic effects in the matter power spectrum.
In Sec.~\ref{subsec:stellar_progenitor}, we review how binary population synthesis codes disagree in modeling the progenitors of compact objects. 
In Sec.~\ref{sec:formalism}, we lay out the general formalism, which applies to any set of discrepant simulators. 
In Sec.~\ref{sec:methods}, we describe the simulation data and the agentic search for equations.
In Sec.~\ref{sec:results}, we evaluate the top-ranked equation and compare it with published models and computational benchmarks.
In Sec.~\ref{sec:discussion}, we derive the building blocks of the equations from the halo model, build a toy model from them and compare it with the top-ranked equation.
In Sec.~\ref{sec:conclusions}, we summarize our results and propose future applications of this approach. 

\section{Theoretical background and motivation}\label{sec:theoretical_motivation}

Two examples illustrate how subgrid prescriptions affect predictions.
In cosmology, hydrodynamical simulations that use different feedback prescriptions predict different suppressions of the matter power spectrum.
In stellar evolution, binary population synthesis codes that use different prescriptions predict different maximum black hole masses.
In this work, we reconcile the hydrodynamical simulations and leave the second example to future work.
\begin{figure*}[t]
  \centering
  \begin{subfigure}[b]{0.48\textwidth}
    \centering
    \includegraphics[width=\linewidth]{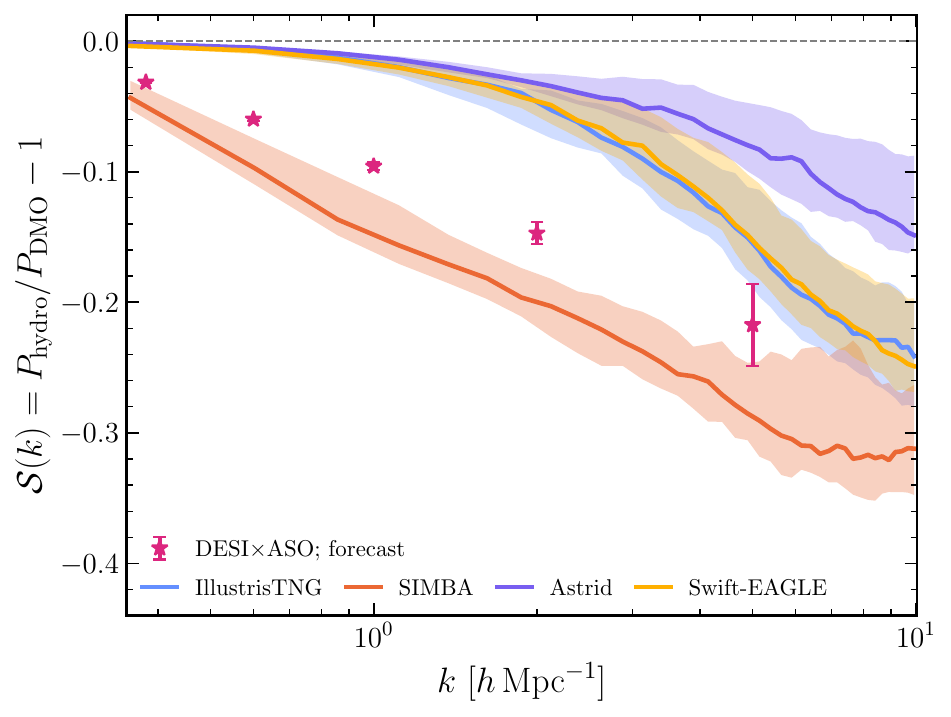}
    \caption{$\suppression$ as a function of $k$.}
    \label{fig:pk_function_k}
  \end{subfigure}
  \hfill
  \begin{subfigure}[b]{0.48\textwidth}
    \centering
    \includegraphics[width=\linewidth]{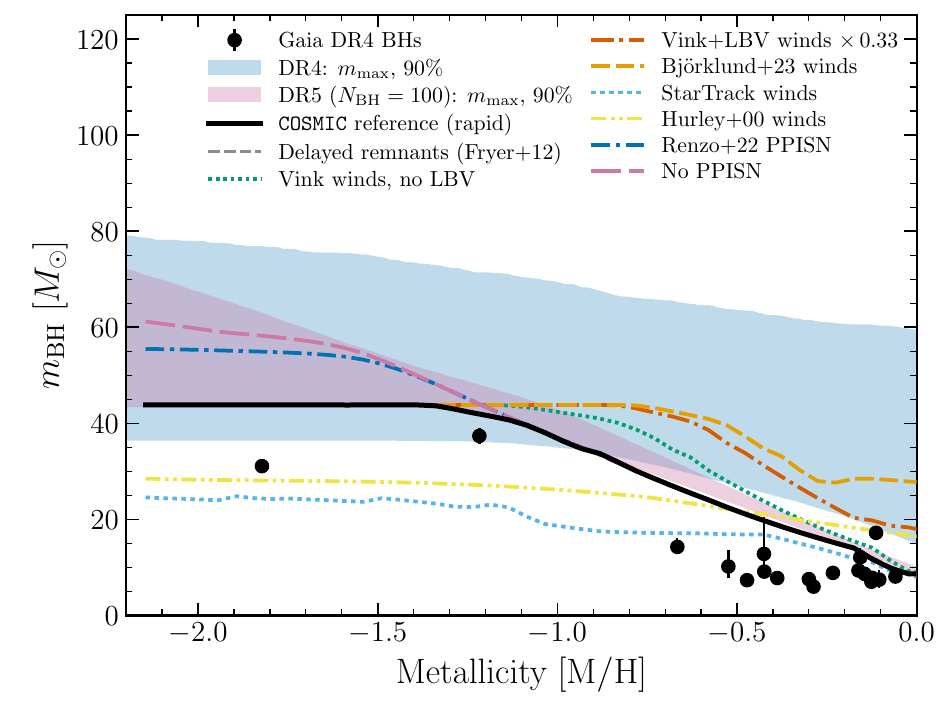}
    \caption{$m_\mathrm{BH}$ as a function of $[\mathrm{M/H}]$.}
    \label{fig:pk_function_fb}
  \end{subfigure}
  \caption{\textbf{Two examples of discrepant simulators.} \textbf{Left:} Baryonic suppression $\suppression$ of the matter power spectrum versus comoving wave number $k$ in four hydrodynamical simulation suites; larger $k$ corresponds to smaller scales. Magenta stars show the forecast for the weak lensing-thermal Sunyaev-Zel'dovich effect cross correlation of Dark Energy Spectroscopic Instrument (DESI) with the Advanced Simons Observatory (ASO)~\citep{Pandey_2023, thesimonsobservatorycollaboration2025simonsobservatorysciencegoals, DESI_2025}. The suites differ by tens of percent because their subgrid models differ, whereas unbiased cosmological inference will require a model of $\suppression$ accurate to the percent level. \textbf{Right:} Maximum black hole (BH) mass versus metallicity for COSMIC~\citep{Breivik_2020} prescriptions that each change one setting of the reference model (black), with the 90\% interval inferred from the 19 Gaia DR4 BHs (blue band, black points) and forecast for Gaia DR5 with 100 BHs (purple)~\citep{Gholamhoseinian:2026nya}. The prescriptions disagree by more than the precision required by DR5. In both examples, calibrating on a single simulator would bias the inference, which motivates marginalizing over the subgrid physics.}
  \label{fig:pk_suppression}
\end{figure*}
\subsection{Baryonic effects in the matter power spectrum}\label{subsec:baryonic_effects}

The matter power spectrum summarizes clustering across scales and underlies weak-lensing, galaxy-clustering, and galaxy-cluster analyses. Rubin Observatory, the Roman Space Telescope, and Euclid will measure these signals with small statistical errors~\citep{Ivezic_2019,Akeson_2019,Euclid_2025}, so the uncertainty in how feedback rearranges matter becomes a leading theoretical limitation~\citep{vanDaalen_2011,Chisari_2019}. 
The nonlinear scales of the matter power spectrum are sensitive not only to baryonic processes in galaxy formation but also to physics beyond the standard model.
Such physics includes dark matter--baryon interactions~\citep{Trendafilova_2025, He_2025}, dark matter self-interactions~\citep{Tulin_2018}, atomic (dissipative) dark matter~\citep{Bansal_2023}, dark acoustic oscillations~\citep{Barron_2026}, warm dark matter~\citep{Viel_2012, Rose_2025_DREAMS}, ultralight (fuzzy) dark matter~\citep{Hu_2000}, and massive neutrinos~\citep{Lesgourgues_2006}. 
However, constraining physics beyond the standard model requires an accurate model of the baryonic effects on the matter power spectrum~\citep{Mummery_2017,Parimbelli_2019,Chisari_2019}. 
Feedback from supernovae and active galactic nuclei (AGN) causes one of the main discrepancies between models of these baryonic effects.
This feedback expels large amounts of gas into the intergalactic medium and suppresses the matter power spectrum in hydrodynamical simulations~\citep{vanDaalen_2011,Chisari_2018,Springel_2018}.
Hydrodynamical simulations model this feedback using effective ``subgrid'' prescriptions, so suites that share a cosmology can predict matter power spectra that differ by tens of percent~\citep{Villaescusa_Navarro_2021,Genel_2026_CAMELS2}, as Fig.~\ref{fig:pk_function_k} shows. 
We measure this effect relative to a matched dark-matter-only (DMO) run sharing the same initial conditions,
\begin{equation}
    \mathcal{S}(k) = \dfrac{P_{\rm{hydro}}(k)}{P_{\rm{DMO}}(k)} - 1 \label{eqn:Pk_suppression}
\end{equation}
where $k$ is the comoving wave number (larger $k$ corresponds to smaller physical scales).
The halo baryon fraction, the fraction of halo mass in ordinary matter, explains much of the variation in $\mathcal{S}$~\citep{vanDaalen_2020,Pandey_2023}, but a useful model must also capture the remaining suite-to-suite differences in Fig.~\ref{fig:pk_function_k}.

Both observations and theoretical models constrain the effects of baryonic feedback.
Observationally, weak-lensing measurements from galaxy surveys, such as the Dark Energy Survey (DES) and the Hyper Suprime-Cam (HSC)~\citep{Chen_2023,Arico_2023,Terasawa_2025,Chisari_2019}, measurements of the kinetic and thermal Sunyaev--Zel'dovich (SZ) effects~\citep{Pandey_2023}, and X-ray and radio observations of the hot gas in galaxy clusters~\citep{McCarthy_2017} constrain these effects.
Theoretical models differ in how they parametrize feedback.
Physically motivated schemes such as HMCode~\citep{Mead_2015,Mead_2021} and baryonification~\citep{Schneider_2015,Schneider_2019,Arico_2020,Arico_2021,Giri_2021,Schneider_2025} expose named parameters, but each scheme sets its own prior ranges, so these priors do not reflect how much the simulation suites disagree.
Halo-baryon relations~\citep{vanDaalen_2020,Salcido_2023,Delgado_2023} and symbolic regression~\citep{Cranmer_2023,Wadekar:2020oov,Delgado:2021cuw,Wadekar:2022cyw,Wadekar_2023,Kammerer_2025,Bartlett:2025wwj} can produce compact equations, but fitting each suite separately does not turn the remaining disagreement into a prior for marginalization.
For example, syren-baryon~\citep{Kammerer_2025} provides a separate symbolic expression, with a model of its uncertainty, for each of the four CAMELS suites.
We search for one equation for all four suites and marginalize over the coefficients that account for their differences.
We test this equation on a suite left out of the fit (Sec.~\ref{subsec:cross_suite_selection}).

\subsection{Stellar progenitor modeling in binary population synthesis}
\label{subsec:stellar_progenitor}
Black holes (BHs) are the remnants of the most massive stars, so their mass spectrum encodes how these stars lose mass and collapse.
Line-driven winds weaken at low metallicity~\citep{Vink_2001}, so metal-poor stars keep more of their mass and leave heavier BHs, up to the onset of pair instability, which opens a gap in the BH mass spectrum above about $45\,M_\odot$~\citep{Barkat_1967,Woosley_2017,Farmer_2019}.
The edge of this gap depends on nuclear reaction rates and on physics beyond the standard model~\citep{Farmer_2019,Croon_2020,Sakstein_2020}, and gravitational-wave catalogs~\citep{LVK_GWTC4_2025} and Gaia astrometry~\citep{ElBadry_2023a,ElBadry_2023b,Panuzzo_2024,Gholamhoseinian:2026nya} now both probe it.
Interpreting either data set requires binary population synthesis, which evolves large populations of binaries using fast, parametrized prescriptions for winds, mass transfer, and core collapse~\citep{Breivik_2020}.
These prescriptions disagree.
In a single code (\texttt{COSMIC}), changing only the wind or pair-instability prescription moves the maximum BH mass at solar metallicity from $9$ to $28\,M_\odot$ and at $[\mathrm{M/H}]=-2$ from $24$ to $60\,M_\odot$ (Fig.~\ref{fig:pk_function_fb}).
Across three codes that evolved one million identical initial binaries, at most 14\% of the progenitors of merging binary BHs were common to any two codes~\citep{Guerrero_2026}.
Phenomenological mass functions fit the data using a few parameters~\citep{LVK_GWTC4_2025,Gholamhoseinian:2026nya}, but calibrating them on one code does not turn the disagreement between codes into a prior for marginalization.
A model of the maximum BH mass must therefore capture the trend common to all prescriptions and carry their disagreement as a calibrated uncertainty, as a model of $\mathcal{S}(k)$ must do in cosmology; we leave this analysis to future work.

\section{Formalism \label{sec:formalism}}

We evaluate each candidate equation across a set of simulators that disagree.
For a fixed physical problem, let $S_1,S_2,\ldots$ denote the simulator families (``suites''). Each suite $S_s$ may include $n_b$ independent realizations (e.g., boxes/runs/seeds), which we index by $b$.
A candidate equation specifies a forward model $f(\mathbf{x};\mathbf{c})$ mapping input features $\mathbf{x}$ to an observable vector $\mathbf{y}$. We assume $f$ is linear in a subset of coefficients $\mathbf{a}$ (e.g., amplitudes) and nonlinear in the remainder $\boldsymbol{\eta}$ so that, for realization $b$,
\begin{equation}
\mathbf{y}_b = X_b(\boldsymbol{\eta})\,\mathbf{a} + \boldsymbol{\epsilon}_b,\label{eq:linear_model}
\end{equation}
where $\mathbf{y}_b\in\mathbb{R}^{n_k}$, $X_b(\boldsymbol{\eta})$ is the design matrix implied by the candidate equation at fixed $\boldsymbol{\eta}$, and $n_k$ is the length of the data vector per realization. 
We write each nonlinear coefficient in coordinates where its posterior is close to Gaussian, for example as the logarithm of a positive scaling.
We develop the formalism for Gaussian priors and test a flat prior informed by the same training data in App.~\ref{app:dependence_prior}.
We score a candidate equation in three steps: Stage~1 fits it to each suite separately, Stage~2 pools these fits into a population distribution of the coefficients across suites, and the cross-suite step uses this population as a prior to predict a held-out suite.
We give the full expressions for Stages~1 and~2 in App.~\ref{app:two_stage_fit}.

\subsection{Stage-1 fit: within-simulator fit \label{subsec:stage1_fit}}

For a given suite $s$, we model the residual covariance as
\begin{equation}
    C_\mathrm{fit} = C_\mathrm{fv} + C_\mathrm{disc} + C_\mathrm{survey}\label{eq:cfit}
\end{equation}
where $C_\mathrm{fv}$ represents within-simulator statistical uncertainty, such as sampling noise, finite resolution and volume, or stochasticity (in cosmology, cosmic variance). The optional model-discrepancy term $C_\mathrm{disc}$~\citep{Kennedy_2001} absorbs systematic effects that the candidate equation does not capture. In App.~\ref{app:model_discrepancy_cov}, we discuss how one might construct $C_\mathrm{disc}$ and its utility in a similar analysis. In our main analysis, we set $C_\mathrm{disc}=0$, but we retain it here for completeness. We include a survey covariance $C_\mathrm{survey}$, the uncertainty of a survey measurement of the observable. In our case, the forecast for the Year 10 (Y10) of LSST sets $C_\mathrm{survey}$ (App.~\ref{app:cfv})~\citep{2018arXiv180901669T}. We place a Gaussian prior on the linear coefficients, $\mathbf{a}\sim\mathcal{N}(\boldsymbol{\mu}_a,\Sigma_a)$, and assume an independent multivariate Gaussian likelihood, 
\begin{equation}
    p(\mathbf{y}|\mathbf{a},\boldsymbol{\eta}) = \prod_{b = 1}^{n_b}\mathcal{N}\bigl(\mathbf{y}_b\mid X_b(\boldsymbol{\eta})\,\mathbf{a}, C_\mathrm{fit}\bigr).\label{eq:stage1_likelihood}
\end{equation}
Because the model is linear in $\mathbf{a}$, we integrate over $\mathbf{a}$ analytically at each point $\boldsymbol{\eta}_g$ of a grid over the nonlinear coefficients, and we weight each grid point by its evidence.
For each suite, this marginalization gives the posterior mean $\hat{\mathbf{c}}_s$ and covariance $W_s$ of the coefficient vector $\mathbf{c}_s=(\mathbf{a},\boldsymbol{\eta})$.
The covariance $W_s$ propagates the uncertainty of both the linear and nonlinear coefficients, including a correction for the finite grid spacing (App.~\ref{app:stage1_details}).

\subsection{Stage-2 fit: hierarchical pooling \label{subsec:stage2_fit}}

In Stage~2, we infer the population mean $\boldsymbol{\mu}$ and between-suite covariance $\Sigma_{\rm suite}$ from the Stage~1 estimates. 
We denote the number of coefficients as $p=n_a+n_\eta$ and $\mathcal{T}$ as the set of training suites; each fold, which holds out one suite (Sec.~\ref{subsec:cross_suite_selection}), has $N_\mathcal{T}$ training suites.
We treat each suite's coefficient vector $\mathbf{c}_s$ as sampled from a common unknown population and the Stage~1 estimate as a noisy observation of that sample, 
\begin{equation}
\mathbf{c}_s|\boldsymbol{\mu},\Sigma_{\rm suite} \sim \mathcal{N}(\boldsymbol{\mu},\Sigma_{\rm suite}),\quad \hat{\mathbf{c}}_s|\mathbf{c}_s \sim \mathcal{N}(\mathbf{c}_s,W_s).\label{eq:stage2_model}
\end{equation}
Integrating out the latent $\mathbf{c}_s$ gives the marginal likelihood of the Stage~1 estimates,
\begin{equation}
\hat{\mathbf{c}}_s|\boldsymbol{\mu},\Sigma_{\rm suite} \sim \mathcal{N}(\boldsymbol{\mu},\Sigma_{\rm suite}+W_s).\label{eq:stage2_marginal} 
\end{equation}
so the covariance of the observed Stage~1 estimate is the sum of the simulator variance $\Sigma_{\rm suite}$ and the Stage~1 covariance $W_s$.
Therefore, a suite whose fit is poorly constrained (large $W_s$) contributes less to the Stage~2 inference than a suite whose fit is well constrained (small $W_s$) and cannot inflate the overall uncertainty on its own. 
Because a finite number of suites cannot resolve the full $p\times p$ covariance $\Sigma_{\rm suite}$, we place an inverse-Wishart prior on it, the standard prior for a covariance matrix, and a flat prior on $\boldsymbol{\mu}$, and we estimate both by their maximum a posteriori (MAP) values (App.~\ref{app:stage2_details}).

\subsection{Cross-suite model and nuisance-parameter selection \label{subsec:cross_suite_selection}}

We score a candidate equation by how well it predicts a suite excluded from the fit~\citep{Fong_2020}.
For each held-out suite $S_j$, we run Stages~1 and 2 on the training set $\mathcal{T}_j$ of all other suites, which gives the population parameters $\boldsymbol{\mu}$ and $\Sigma_{\rm suite}$ of this fold. Every quantity used to predict $S_j$ is built from $\mathcal{T}_j$ alone; we leave this dependence on the fold implicit.
We split the coefficients $\mathbf{c}=(\mathbf{a},\boldsymbol{\eta})$ into the set $\mathcal{V}$ that we allow to vary across suites and the remaining set $\bar{\mathcal{V}}$ that we fix.
We marginalize over $\mathbf{c}_{\mathcal{V}}$ as nuisance parameters and set $\mathbf{c}_{\bar{\mathcal{V}}}$ to its conditional mean given $\mathbf{c}_{\mathcal{V}}$ under the Stage~2 Gaussian [Eq.~\eqref{eq:conditional_mean} of App.~\ref{app:conditional_mean}], which keeps the correlations between $\bar{\mathcal{V}}$ and $\mathcal{V}$ without adding nuisance dimensions.
Each realization $b$ of $S_j$ takes its own varying coefficients $\mathbf{c}_{b,\mathcal{V}}$, so we integrate over $\mathbf{c}_{b,\mathcal{V}}$ once per realization, using the Stage~2 population as its prior,
\begin{equation}
\begin{split}
    Z_{{\rm pred},b}={}&\int d\mathbf{c}_{b,\mathcal{V}}\;
    \mathcal{N}\bigl(\mathbf{c}_{b,\mathcal{V}}\mid\boldsymbol{\mu}_{\mathcal{V}},\Sigma_{{\rm suite},\mathcal{V}\mathcal{V}}\bigr)\\
    &\times\mathcal{N}\bigl(\mathbf{y}_b\mid f(\mathbf{x}_b;\mathbf{c}_b),\,C_{{\rm fit},b}\bigr),\\
    \log Z_{{\rm pred},j}={}&\sum_{b=1}^{n_b}\log Z_{{\rm pred},b},
\end{split}\label{eq:predictive_evidence}
\end{equation}
where $C_{{\rm fit},b}$ is the covariance of Eq.~\eqref{eq:cfit} for realization $b$ of $S_j$: its finite-volume term is the mean of $C_\mathrm{fv}$ over the training suites $\mathcal{T}_j$, because the finite-volume covariance of a new simulator is not available before it is predicted (App.~\ref{app:cfv}). Using the training mean is the choice we make; another analysis can instead use the held-out suite's own finite-volume covariance, and the ranking of the equations depends on this choice.

We use a Gaussian likelihood as a first approximation.
Integrating over $\mathbf{c}_{b,\mathcal{V}}$, rather than fitting it, keeps each realization from calibrating its own coefficients and charges each varying coefficient for the prior volume it occupies in every realization.

Stage~1 gives all boxes of a training suite one set of coefficients, whereas Eq.~\eqref{eq:predictive_evidence} gives each held-out box its own. We make this choice because an analysis of data fits one universe, whose feedback is a single draw from the population; each held-out box plays the role of that universe. Another analysis can instead let all boxes of a held-out suite share one draw, and the ranking of the equations depends on this choice.

In App.~\ref{app:dependence_prior}, we replace the Gaussian population prior of Eq.~\eqref{eq:predictive_evidence} by a flat prior.
Each coefficient of $\mathbf{c}_{b,\mathcal{V}}$ is then uniform between the 1st and 99th percentiles of its fits to the realizations of $\mathcal{T}_j$, and we set $\mathbf{c}_{b,\bar{\mathcal{V}}}=\boldsymbol{\mu}_{\bar{\mathcal{V}}}$.
We sum over folds to obtain $\log Z_{\rm cross}=\sum_j\log Z_{{\rm pred},j}$; a larger $\log Z_{\rm cross}$ means the equation transfers better to an unseen suite.

We grow $\mathcal{V}$ one coefficient at a time, and accept the larger set $\mathcal{V}'$ only when
\begin{equation}
    \log Z_{\rm cross}(\mathcal{V}')-\log Z_{\rm cross}(\mathcal{V})>\sigma_{\rm fold},\label{eq:promotion_rule}
\end{equation}
where $\sigma_{\rm fold}$ is the standard deviation of $\log Z_{{\rm pred},j}(\mathcal{V})$ across folds.
We report $\log Z_{\rm cross}$ and $\sigma_{\rm fold}$ in nats (natural-logarithm units) per held-out box, dividing both by the 3726 held-out boxes.
Ties favor fewer varying coefficients, then the simpler equation.
In machine-learning terms, holding out one suite at a time is leave-one-domain-out validation, with each simulator as a domain.
Unlike a validation loss, however, $\log Z_{\rm cross}$ charges each varying coefficient for its prior volume, so the promotion rule admits a coefficient only when it improves the prediction of the held-out suites by more than their scatter across folds.

We also report two losses for each box $b$ of $S_j$, $L=r^\top\bigl(C_{{\rm fit},b}\bigr)^{-1}r$, where $r=\Delta\mathcal{S}$ is the residual of the predicted suppression.
The zero-shot loss $L_0$ uses no data from the held-out suite: it sets every coefficient to the mean of the fold prior.
The adapted loss $L_\mathrm{MAP}$ fits the coefficients in $\mathcal{V}$ to the box, at their maximum a posteriori values, and sets the others to their conditional mean [Eq.~\eqref{eq:conditional_mean}].
We average each loss over the boxes of a held-out suite.

\section{Methodology}\label{sec:methods}
\subsection{Data}\label{subsec:data}

We use four first-generation, fully public hydrodynamical simulation suites from Cosmology and Astrophysics with MachinE Learning Simulations (CAMELS)\footnote{\url{https://camels.readthedocs.io}}~\citep{Villaescusa_Navarro_2021,Villaescusa_Navarro_2023}: IllustrisTNG~\citep{TNG}, SIMBA~\citep{SIMBA}, Astrid~\citep{Astrid,Ni_2022}, and Swift-EAGLE~\citep{SWIFT,EAGLE,Crain_2015}.
Each simulation evolves a periodic cube $25\,h^{-1}\mathrm{Mpc}$ on a side, following gas, stars, and black holes alongside gravity; a matched dark-matter-only run shares the same cosmology and initial conditions, so differencing the two isolates the suppression $\suppression$ in Eq.~\eqref{eqn:Pk_suppression} without contamination from cosmic variance.
For each suite, we use 1,000 Latin-hypercube (LH) simulations that vary $\Omega_m$, $\sigma_8$, four suite-specific feedback parameters, and initial conditions.
We treat the LH boxes as independent because each has its own initial conditions and parameters. Only the subgrid model is common to a suite.
We estimate cosmic-variance scatter from 27 additional simulations (CV) that fix cosmology and feedback but vary initial conditions. The four suites therefore contain 4,108 hydrodynamical boxes before cuts.
The feedback parameters are not directly observable and differ across suites, so we withhold them from the equation-discovery agent.
At $z=0$, we use the public CAMELS matter-power suppression in 16 $k$-bins with $k\le10\,h\,\mathrm{Mpc}^{-1}$, chosen from the 39 native bins of the CAMELS datasets.
From the halo catalogs, we compute the halo baryon fraction $f_b = M_{\rm baryon,200c}/M_{\rm total,200c}$, averaged over group-scale halos of mass $5\times10^{12}<M_\mathrm{200c}<10^{14}\,h^{-1}M_\odot$. 
We define the observable baryon deficit $D=\fcosmic-f_b$, where $\fcosmic=\Omega_b/\Omega_m$ is the cosmic baryon fraction, and the retained fraction $q=f_b/\fcosmic$, so that $D=\fcosmic(1-q)$. X-ray, Sunyaev--Zel'dovich and fast-radio-burst observations, with weak-lensing halo masses, constrain $D$ in group-scale halos~\citep{Khalil_2026,Schneider_2026,Hadzhiyska_2025,Pandey_2022,Connor_2025,Siegel_2026}, and studies of CAMELS link these observables to $\mathcal{S}$~\citep{Pandey_2023,Delgado_2023,Medlock_2025}. These measurements refer to $R_\mathrm{500c}$ and count gas only, so applying the equation to data requires converting them to $R_\mathrm{200c}$. We discard about 70 simulations per suite that have too few resolved halos to estimate $f_b$ reliably.
Figure~\ref{fig:pk_suppression} shows that all four suites follow a similar broad trend but disagree by tens of percent at small scales. We test transferability by holding out each suite in turn and fitting the other three.

\subsection{Agentic loop setup}\label{subsec:agentic_loop}

We find candidate equations with an agentic loop that scores every proposed equation by its cross-suite evidence (Fig.~\ref{fig:agentic_loops}).
Our loop is inspired by AgenticTuner~\citep{Tirapongprasert_2026}, an agentic system for calibrating cosmological simulations: we borrow its fresh agent per trial, shared lab notebook and fixed trial budget, and apply them to equation discovery instead of parameter calibration.

\tikzset{agentloops/.style={
  font=\sffamily\small,
  box/.style={draw=black, line width=0.9pt, align=center, rounded corners=2pt,
      minimum height=1.9cm, text width=3.1cm, inner sep=3pt, fill=white},
  agent/.style={box, draw=NavyBlue, fill=NavyBlue!6},
  io/.style={box, minimum height=1.5cm, text width=2.9cm, fill=black!4},
  cheap/.style={box, draw=ForestGreen, fill=ForestGreen!6},
  costly/.style={box, draw=BurntOrange, fill=BurntOrange!8, line width=1.3pt},
  decision/.style={diamond, draw=black, line width=0.9pt, aspect=1.6, align=center,
      inner sep=1pt, fill=white, font=\sffamily\scriptsize},
  arr/.style={-{Latex[length=2.6mm,width=2.1mm]}, line width=0.9pt},
  small/.style={font=\sffamily\scriptsize, align=center},
  loopL/.style={font=\sffamily\footnotesize\bfseries, align=left, anchor=north west},
  panel/.style={font=\sffamily\normalsize\bfseries, anchor=north west}
}}

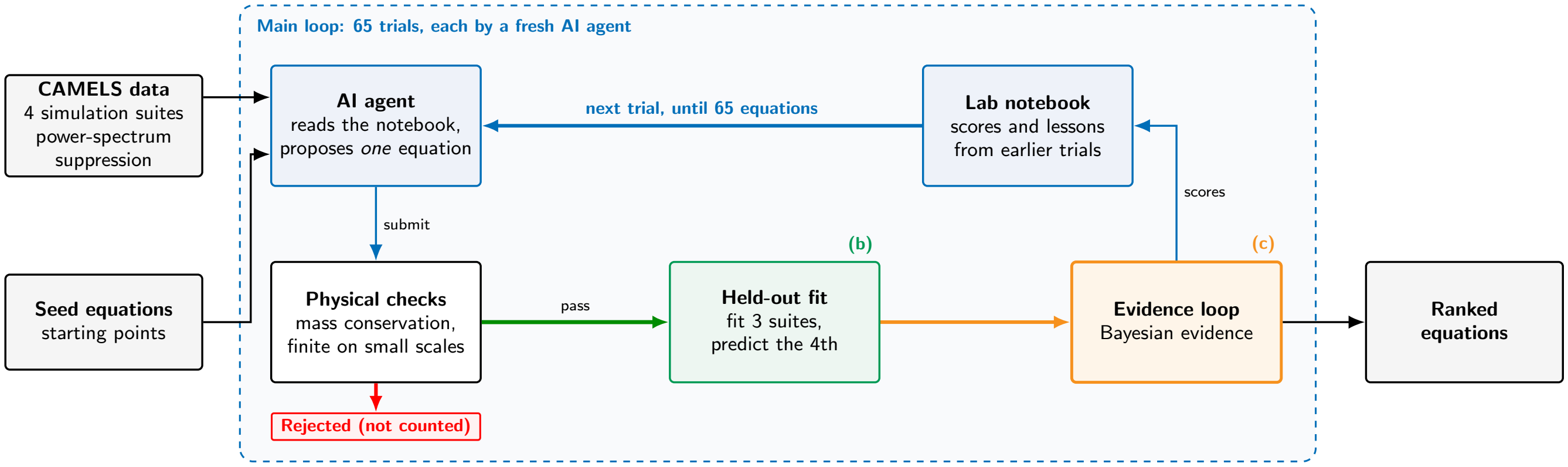
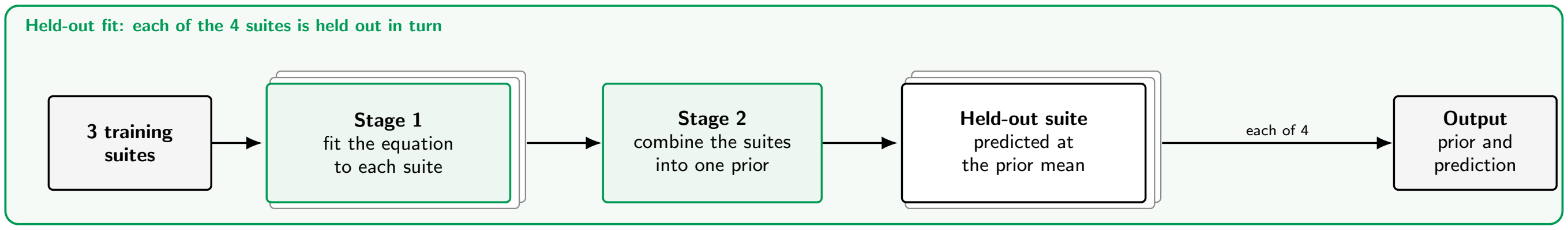
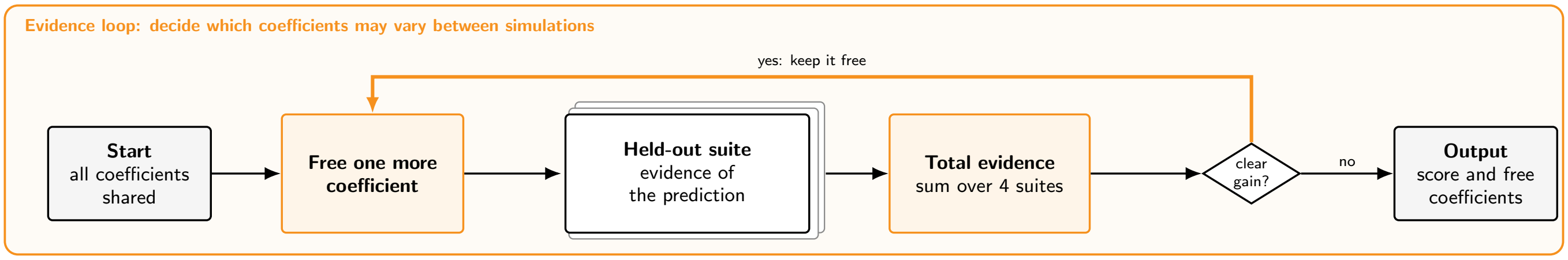
\begin{figure*}[htbp]
  \centering
  \setlength{\parskip}{0pt}   %
  \begin{subfigure}{\textwidth}
  \centering
  \resizebox{\linewidth}{!}{\begin{tikzpicture}[agentloops]
    \path (-1.65,0) (23.45,0);   %
    \draw[NavyBlue, line width=0.8pt, dashed, rounded corners=6pt, fill=NavyBlue!2]
      (2.15,-2.05) rectangle (19.15,5.15);
    \node[loopL, text=NavyBlue] at (2.3,5.05)
      {Main loop: 65 trials, each by a fresh AI agent};

    \node[io] (data) at (0,3.25)
      {\textbf{CAMELS data}\\4 simulation suites\\power-spectrum suppression};
    \node[io] (seed) at (0,0.15)
      {\textbf{Seed equations}\\starting points};

    \node[agent] (agent) at (4.3,3.25)
      {\textbf{AI agent}\\reads the notebook,\\proposes \emph{one} equation};
    \node[agent] (notebook) at (14.6,3.25)
      {\textbf{Lab notebook}\\scores and lessons\\from earlier trials};

    \node[box] (checks) at (4.3,0.15)
      {\textbf{Physical checks}\\mass conservation,\\finite on small scales};
    \node[cheap] (screen) at (10.6,0.15)
      {\textbf{Held-out fit}\\fit 3 suites,\\predict the 4th};
    \node[font=\sffamily\footnotesize\bfseries, text=ForestGreen, anchor=south east]
      at (screen.north east) {(b)};
    \node[costly] (evidence) at (16.95,0.15)
      {\textbf{Evidence loop}\\Bayesian evidence};
    \node[font=\sffamily\footnotesize\bfseries, text=BurntOrange, anchor=south east]
      at (evidence.north east) {(c)};
    \node[draw=red, fill=red!5, text=red, rounded corners=1pt, line width=0.8pt,
          font=\sffamily\footnotesize\bfseries, inner xsep=4pt, inner ysep=2pt]
      (reject) at (4.3,-1.5) {Rejected (not counted)};

    \node[io, minimum height=1.9cm] (pool) at (21.5,0.15)
      {\textbf{Ranked}\\\textbf{equations}};

    \draw[arr] ([yshift=0.45cm]data.east) -- ([yshift=0.45cm]agent.west);   %
    \draw[arr] (seed.east) -- ++(0.75,0) |- ([yshift=-0.45cm]agent.west);
    \draw[arr, NavyBlue] (agent.south) -- node[midway, right, small, text=black] {submit} (checks.north);
    \draw[arr, draw=green!55!black, line width=1.8pt] (checks.east) -- node[midway, above, small] {pass} (screen.west);
    \draw[arr, draw=BurntOrange, line width=1.6pt] (screen.east) -- (evidence.west);
    \draw[arr, NavyBlue] (evidence.north) |- node[pos=0.25, right, small, text=black] {scores} (notebook.east);
    \draw[arr, NavyBlue, line width=1.6pt] (notebook.west) --
      node[midway, above, font=\sffamily\footnotesize\bfseries, text=NavyBlue] {next trial, until 65 equations}
      (agent.east);
    \draw[arr, draw=red, line width=1.6pt] (checks.south) -- (reject.north);
    \draw[arr] (evidence.east) -- (pool.west);

  \end{tikzpicture}}
  \caption{Main loop}
  \label{fig:agentic_loops_main}
  \end{subfigure}

  \vspace{0.8em}
  \begin{subfigure}{\textwidth}
  \centering
  \resizebox{\linewidth}{!}{\begin{tikzpicture}[agentloops]
    \path (-1.65,-5) (23.45,-5);   %
    \begin{scope}[yshift=5cm]   %
    \draw[ForestGreen, line width=1.0pt, rounded corners=6pt, fill=ForestGreen!3]
      (-1.6,-8.3) rectangle (23.4,-11.8);
    \node[loopL, text=ForestGreen] at (-1.4,-8.4)
      {Held-out fit: each of the 4 suites is held out in turn};

    \node[io, text width=2.4cm] (train) at (0.4,-10.5)
      {\textbf{3 training}\\\textbf{suites}};

    \draw[black!45, line width=0.6pt, rounded corners=2pt, fill=white] (2.75,-11.45) rectangle (6.75,-9.35);
    \draw[black!45, line width=0.6pt, rounded corners=2pt, fill=white] (2.65,-11.55) rectangle (6.65,-9.45);
    \node[cheap, text width=3.7cm] (stage1) at (4.55,-10.5)
      {\textbf{Stage 1}\\fit the equation\\to each suite};

    \node[cheap, text width=3.3cm] (stage2) at (9.75,-10.5)
      {\textbf{Stage 2}\\combine the suites\\into one prior};

    \draw[black!45, line width=0.6pt, rounded corners=2pt, fill=white] (12.95,-11.45) rectangle (16.95,-9.35);
    \draw[black!45, line width=0.6pt, rounded corners=2pt, fill=white] (12.85,-11.55) rectangle (16.85,-9.45);
    \node[box, text width=3.7cm] (zeroshot) at (14.75,-10.5)
      {\textbf{Held-out suite}\\predicted at\\the prior mean};

    \node[io, text width=2.4cm] (cheapout) at (22.0,-10.5)
      {\textbf{Output}\\prior and\\prediction};

    \draw[arr] (train.east) -- ([xshift=-0.05cm]stage1.west);
    \draw[arr] ([xshift=0.25cm]stage1.east) -- (stage2.west);
    \draw[arr] (stage2.east) -- ([xshift=-0.05cm]zeroshot.west);
    \draw[arr] ([xshift=0.25cm]zeroshot.east) -- node[midway, above, small] {each of 4} (cheapout.west);
    \end{scope}
  \end{tikzpicture}}
  \caption{Held-out fit}
  \label{fig:agentic_loops_cheap}
  \end{subfigure}

  \vspace{0.8em}
  \begin{subfigure}{\textwidth}
  \centering
  \resizebox{\linewidth}{!}{\begin{tikzpicture}[agentloops]
    \path (-1.65,-9) (23.45,-9);   %
    \begin{scope}[yshift=-4.5cm]   %
    \draw[BurntOrange, line width=1.0pt, rounded corners=6pt, fill=BurntOrange!3]
      (-1.6,-3.3) rectangle (23.4,-7.3);
    \node[loopL, text=BurntOrange] at (-1.4,-3.4)
      {Evidence loop: decide which coefficients may vary between simulations};

    \node[io, text width=2.4cm] (start) at (0.4,-6.0)
      {\textbf{Start}\\all coefficients\\shared};
    \node[costly, line width=0.9pt, text width=2.7cm] (try) at (4.3,-6.0)
      {\textbf{Free one more}\\\textbf{coefficient}};

    \draw[black!45, line width=0.6pt, rounded corners=2pt, fill=white] (7.55,-6.95) rectangle (11.55,-4.85);
    \draw[black!45, line width=0.6pt, rounded corners=2pt, fill=white] (7.45,-7.05) rectangle (11.45,-4.95);
    \node[box, text width=3.7cm] (fold) at (9.35,-6.0)
      {\textbf{Held-out suite}\\evidence of\\the prediction};

    \node[costly, line width=0.9pt, text width=3.0cm] (sum) at (14.2,-6.0)
      {\textbf{Total evidence}\\sum over 4 suites};
    \node[decision] (promote) at (18.4,-6.0)
      {clear\\gain?};
    \node[io, text width=2.4cm] (output) at (22.0,-6.0)
      {\textbf{Output}\\score and free\\coefficients};

    \draw[arr] (start.east) -- (try.west);
    \draw[arr] (try.east) -- ([xshift=-0.05cm]fold.west);
    \draw[arr] ([xshift=0.25cm]fold.east) -- (sum.west);
    \draw[arr] (sum.east) -- (promote.west);
    \draw[arr] (promote.east) -- node[midway, above, small] {no} (output.west);
    \draw[arr, draw=BurntOrange, line width=1.6pt] (promote.north) -- ++(0,1.05) -|
      node[pos=0.25, above, small, text=black] {yes: keep it free}
      (try.north);
    \end{scope}
  \end{tikzpicture}}
  \caption{Evidence loop}
  \label{fig:agentic_loops_expensive}
  \end{subfigure}
  \caption{\textbf{Agentic equation search combined with a hierarchical Bayesian inference harness.} We search for compact equations for the baryonic suppression $\suppression$ whose coefficients transfer between simulation suites. (a) In each trial, a fresh AI agent reads the lab notebook and proposes one equation. An equation that fails the physical checks is rejected and does not count toward the 65 trials. Every other equation is fitted with each suite held out in turn and then scored in the evidence loop; every score returns to the notebook. (b) The held-out fit holds out each suite in turn. Stage~1 fits the equation to each training suite [Eq.~\eqref{eq:stage1_moments}], Stage~2 combines the fits into a population prior [Eq.~\eqref{eq:stage2_mu}], and the held-out suite is predicted at the mean of that prior. (c) The evidence loop starts with every coefficient shared by all simulations and frees one coefficient at a time. It scores each choice by the predictive evidence summed over the held-out suites, $\log Z_{\rm cross}$ [Eq.~\eqref{eq:predictive_evidence}], and keeps a coefficient free only when the gain exceeds $\sigma_{\rm fold}$ [Eq.~\eqref{eq:promotion_rule}]. The search thus ranks equations by how well they predict unseen suites and identifies the few coefficients that must vary across suites.}
  \label{fig:agentic_loops}
\end{figure*}

An agentic search can impose physical requirements that are hard to express as constraints in symbolic regression, and it refines each equation using the scores and residuals of the earlier ones.
For the baryonic suppression of the matter power spectrum, we impose four physical requirements on the form of $\suppression$:
\begin{enumerate}
\item \textit{Large-scale limit.} The suppression must satisfy $\suppression\rightarrow 0$ as $k\rightarrow 0$ because feedback redistributes matter within a finite region rather than changing the total amount of matter.
\item \textit{Mass and momentum conservation.} A localized, isotropic redistribution of baryons produces a leading low-$k$ correction proportional to $k^2R_\mathrm{ej}^2$ and to the displaced baryonic mass, where $R_\mathrm{ej}$ is the characteristic ejection radius. Mass conservation eliminates a constant contribution, while momentum conservation eliminates the direction-dependent dipole term linear in $\mathbf{k}$.
\item \textit{Small-scale boundedness.} The predicted suppression must remain finite as $k$ increases, excluding forms that grow without limit.
 \item \textit{End-slope consistency.} At the fitted coefficients, for at least 90\% of the boxes, the change of $\suppression$ between the last two $k$-bins ($k=8.67$ and $9.92\,h\,\mathrm{Mpc}^{-1}$) must lie within the range the simulations span, $-0.040$ to $+0.036$. This requirement permits a small-scale turnover, such as the recovery that star formation produces, but rejects slopes steeper than the simulations show.
\end{enumerate}
We start the loop from five seed forms proposed by the agent.
The pipeline, not the agent, checks the first three requirements symbolically and the fourth at the fitted coefficients.
An equation that fails any of the four requirements is rejected and does not count toward the trial budget.

An equation that passes enters the evidence loop.
For each held-out suite in turn, the loop fits the equation to the other three suites with Stages~1 and~2 (Secs.~\ref{subsec:stage1_fit} and~\ref{subsec:stage2_fit}) and computes the predictive evidence of the held-out suite (Sec.~\ref{subsec:cross_suite_selection}).
It sums the evidence over the four suites into $\log Z_\mathrm{cross}$.
It grows the set $\mathcal{V}$ of varying coefficients one at a time and keeps a coefficient only when it passes the promotion rule of Eq.~\eqref{eq:promotion_rule}.

In total, 70 equations passed through the loop: the 5 seed forms and 65 further equations proposed by agents.
Each trial is a fresh \texttt{Claude Opus 5.5} agent with default sampling settings and no memory of earlier trials except a shared lab notebook.
For each earlier trial, the notebook records the expression, its scores, its residuals and the notes of earlier agents.
The agent may run Python on the CAMELS data and read the scoring code.
Before it submits one equation, it records a hypothesis and a predicted score in the notebook; after scoring, it records the outcome and stops.
Three agents work in parallel.
Before submitting, each agent reads the other agents' proposals in the notebook and picks a different change.
The pipeline scores one equation at a time, and the search stops after 65 equations that pass all four requirements.
Each agent may read only the data, the scoring code, the seed forms and the notebook, and we log every tool call for audit.
During the search, the agents see the same scores that we report. The search for the functional form therefore uses all four suites. The held-out test applies to the coefficients: a closed-form equation has a few coefficients that we can fit fairly to a held-out suite under the prior from the other suites, whereas the latent parameters of a random forest cannot be fixed this way (Sec.~\ref{sec:results}).
Every fit and every score uses $C_\mathrm{fit}=C_\mathrm{fv}/\alpha_\mathrm{H}+C_\mathrm{survey}$ [Eq.~\eqref{eq:cfit} with $C_\mathrm{disc}=0$; App.~\ref{app:cfv}]. Here, $\alpha_\mathrm{H}$ is the Hartlap factor, which corrects the inverse of a covariance estimated from a finite number of simulations~\citep{Hartlap_2007}, and $C_\mathrm{survey}$ is the LSST Y10 covariance~\citep{2018arXiv180901669T}.

\section{Results}\label{sec:results}

We evaluate the top-ranked equation from the agentic loop of Sec.~\ref{sec:methods} on held-out suites and compare it with published models and non-agentic searches.

Of the 70 candidate equations, the agentic loop ranks the following equation first by $\log Z_\mathrm{cross}$,
\begin{widetext}
\begin{equation}
\begin{aligned}
\mathcal{S} &= -D\,W_4(u)\,\bigl[A + 1.15\,V_1(u)\bigr] + \left(E\,\fcosmic - C\,\frac{D^3}{\fcosmic^2}\right)\frac{x^2}{\left(1+x^6\right)^{1/3}} - 0.72\,D\,q^{1/2}\,V_1\!\left[\left(\frac{k}{k_\ast}\right)^{4}\right].
\end{aligned}
\label{eq:rank1}
\end{equation}
\end{widetext}
Here, $\tilde{D} = D/0.05$. The scaled wave numbers are $u = k\,(D/f_b)^{1/2}/k_0$ and $x = k\,\tilde{D}^{3/4}/k_1$, with $k_\ast = 5\,h\,\mathrm{Mpc}^{-1}$. The windows are $W_n(u) = u^n/(1+u^2)^{n/2}$, with $W \equiv W_2$, and $V_n(v) = v/(1+v)^n$. The coefficients $A$, $C$, $E$, $k_0$ and $k_1$ are fitted; the other constants, such as 1.15, 0.72 and $k_\ast$, were chosen by the agents.
Equation~\eqref{eq:rank1} has three terms: near rearrangement, far ejection and a fixed inner term, in order of appearance.
Its $\log Z_\mathrm{cross}$ lies 2.5~nats per box above that of the best seed form (Table~\ref{tab:results}).
Table~\ref{tab:rank1_coefficients} lists the fitted coefficients of each suite and their prior.
The promotion ladder (Table~\ref{tab:ladder_cfit}) lets two coefficients vary across suites: the scale $k_1$ and the amplitude $E$ of the far-ejection term.
A third varying coefficient raises $\log Z_\mathrm{cross}$ by less than $\sigma_\mathrm{fold}$, so the promotion rule [Eq.~\eqref{eq:promotion_rule}] does not admit it.
The suites therefore differ mainly in the reach and the strength of the far ejection.
We interpret each term in Sec.~\ref{sec:discussion}.

\begin{table*}[t]
  \centering\small
  \caption{\textbf{Coefficients of the rank~1 equation} [Eq.~\eqref{eq:rank1}]. For each suite, the Stage-1 posterior mean and standard deviation $\sqrt{\diag W_s}$ [Eq.~\eqref{eq:grid_correction}]; in the last column, the population mean $\boldsymbol{\mu}$ and between-suite standard deviation $\sqrt{\diag\Sigma_\mathrm{suite}}$ of Stage~2 fitted to all four suites, the prior for a new simulator. Each fold of Sec.~\ref{subsec:cross_suite_selection} fits Stage~2 on three of the four suites. $A$, $C$ and $E$ are dimensionless; the scales are $\log_{10}$ of $k_0$ and $k_1$ in $h\,\mathrm{Mpc}^{-1}$.\label{tab:rank1_coefficients}}
  \begin{tabular}{lccccc}
    \toprule
    Coefficient & IllustrisTNG & SIMBA & Astrid & Swift-EAGLE & Prior (all suites) \\
    \midrule
    $A$ & $-0.12\pm0.01$ & $0.71\pm0.01$ & $0.83\pm0.01$ & $-0.12\pm0.01$ & $0.32\pm0.25$ \\
    $C$ & $0.90\pm0.14$ & $0.50\pm0.05$ & $0.08\pm0.01$ & $0.01\pm0.09$ & $0.34\pm0.16$ \\
    $E$ & $-0.47\pm0.01$ & $-0.09\pm0.02$ & $0.00\pm0.01$ & $-0.62\pm0.01$ & $-0.30\pm0.14$ \\
    $\log_{10}k_0$ & $-0.25\pm0.01$ & $-0.30\pm0.01$ & $-0.05\pm0.01$ & $-0.15\pm0.01$ & $-0.19\pm0.05$ \\
    $\log_{10}k_1$ & $0.78\pm0.02$ & $0.85\pm0.02$ & $-1.05\pm0.21$ & $0.85\pm0.02$ & $0.40\pm0.43$ \\
    \bottomrule
  \end{tabular}
\end{table*}

The top of the ranking is flat.
The best equations of the five best structural families in Table~\ref{tab:results} lie within 0.31~nats per box of the rank~1 equation, against $\sigma_\mathrm{fold}=0.45$~nats per box.
They share the windows of both ejection terms and differ in how the amplitudes scale: a factor $(\sigma_8/0.8)^{1/2}$ or $(\fcosmic+f_b)/2$ in the far ejection, a separate window $1.2\,x$ for its deficit part, or a factor $1/q$ in the near rearrangement.
Within a family, the equations differ only in the inner term or in the coefficient of $V_1(u)$, which sets how the near rearrangement grows with depth.
The simplest equation within $\sigma_\mathrm{fold}$ of the rank~1 equation drops the inner term.
The data therefore fix the two ejection terms but constrain the inner term and the depth growth only weakly.

\begin{figure}[htbp]
  \centering
  \includegraphics[width=\columnwidth]{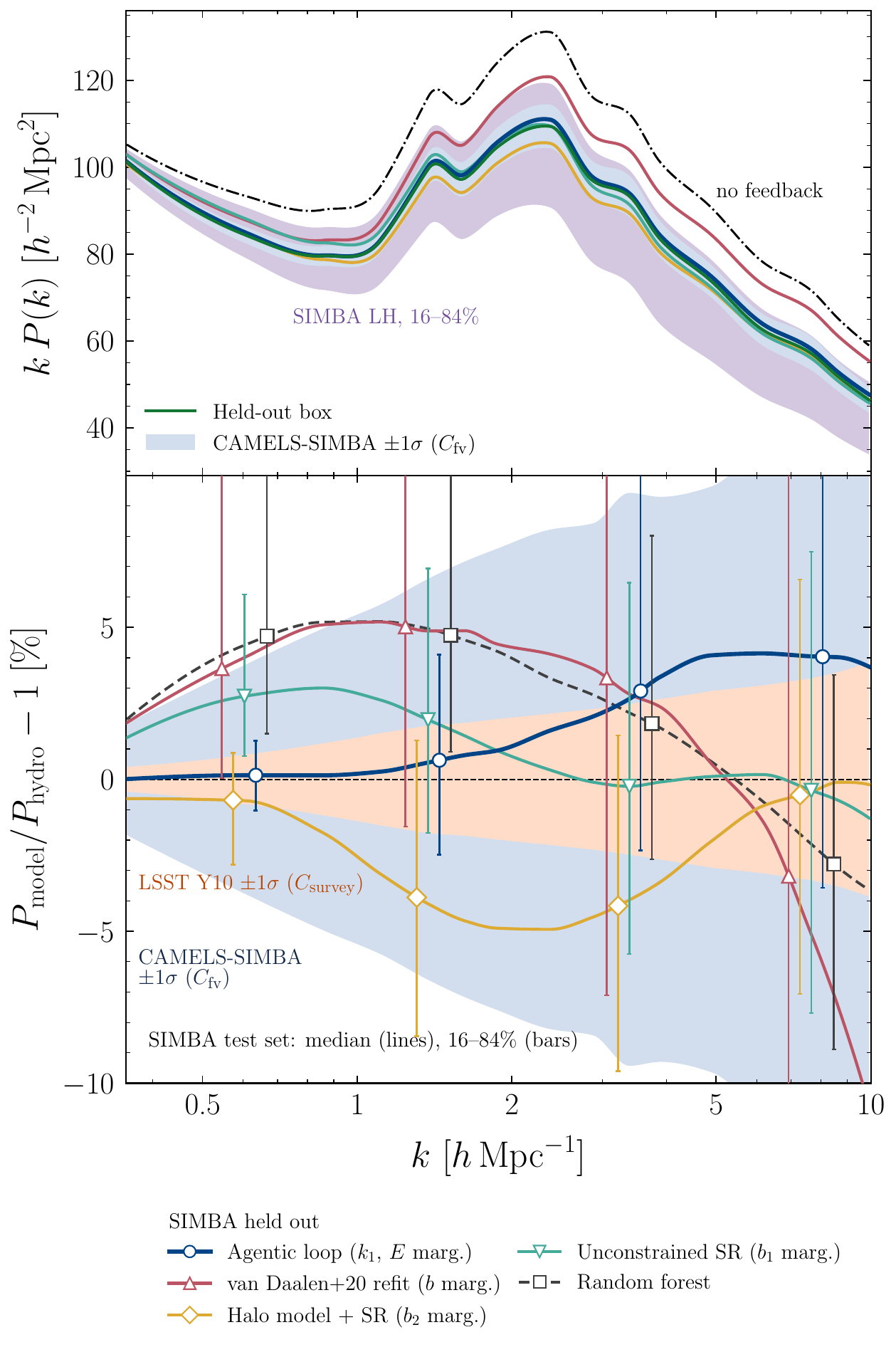}
  \caption{\textbf{Prediction for held-out SIMBA simulations,} with each model fit on the other three training suites. Top: $k\,P(k)$ of the median held-out box, with the 16--84\% range of the SIMBA boxes. Bottom: median (lines) and 16--84\% range of the fractional error $P_\mathrm{model}/P_\mathrm{hydro}-1$ over all SIMBA boxes, for the adapted fits and the zero-shot random forest. Adapting two coefficients brings the error of the rank~1 equation on large scales well below that of the zero-shot random forest and the refit relation of \citet{vanDaalen_2020}.}
  \label{fig:money_plot}
\end{figure}

\begin{figure*}[htbp]
  \centering
  \includegraphics[width=\textwidth]{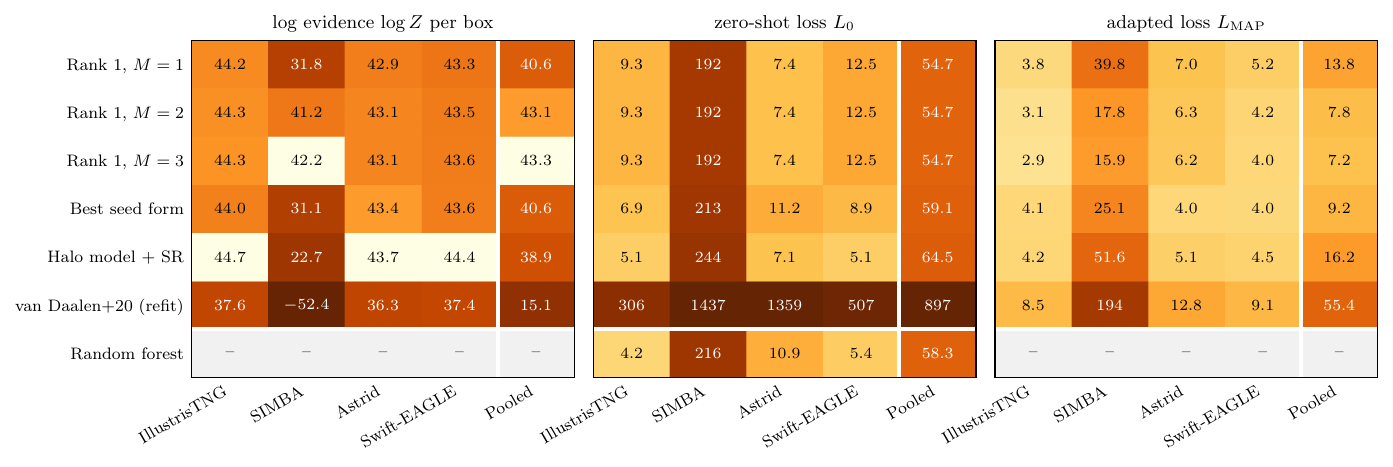}
  \caption{\textbf{Held-out evidence and losses by simulation suite.} The rank~1 equation has the highest pooled log-evidence, and SIMBA separates the equations most. Rows show the rank~1 equation with $M=1$--3 marginalized coefficients, the best seed form, halo-model symbolic regression, the refit relation of \citet{vanDaalen_2020} and a random forest, which has no evidence or adapted fit (dashes); columns show the held-out suite, and the last column pools all held-out boxes. Left: log-evidence per box [Eq.~\eqref{eq:predictive_evidence}], which rewards coefficients that transfer between suites. Middle and right: zero-shot loss $L_0$ and adapted loss $L_\mathrm{MAP}$, the $\chi^2$ of each box before and after fitting the marginalized coefficients (Sec.~\ref{subsec:cross_suite_selection}), averaged over the boxes of each suite. Darker shading means worse results. The random forest has a pooled zero-shot loss close to that of the rank~1 equation but cannot be adapted to a new simulation.}
  \label{fig:heldout_losses}
\end{figure*}

In Fig.~\ref{fig:money_plot}, we show the predictions of the rank~1 equation and of the benchmarks for the held-out SIMBA suite.
The SIMBA suite is the hardest for every model (Fig.~\ref{fig:heldout_losses}).
Its feedback spreads baryons much farther than that of the other suites.
In the fiducial models, about 40\% of baryons move beyond 1~Mpc in SIMBA, compared with about 10\% in IllustrisTNG and Astrid~\citep{gebhardt2023cosmologicalbaryonspreadimpact}.
After adaptation, the median error of the rank~1 equation in $P(k)$ grows from nearly zero at $k=0.36\,h\,\mathrm{Mpc}^{-1}$ to 4\% at $k\approx5\,h\,\mathrm{Mpc}^{-1}$.
We train a random forest on all boxes of the three training suites. It has 300 trees and at least five boxes per leaf, and it predicts all 16 $k$-bins at once. Its inputs are $f_b/\fcosmic$, $D$, $\Omega_m$, $\sigma_8$, $\fcosmic$ and the halo baryon fraction in six halo-mass bins divided by $\fcosmic$.
Without adaptation, the random forest has an error of 2\% at $k=0.36\,h\,\mathrm{Mpc}^{-1}$ and 5\% near $k=1\,h\,\mathrm{Mpc}^{-1}$.

Most equations of unconstrained symbolic regression, including the best one in Fig.~\ref{fig:money_plot}, fail the physical requirements.
We therefore also run halo-model symbolic regression, which searches within a template that displaces mass as baryonification models do (App.~\ref{app:ablation_sr}).
We score the symbolic-regression equations with the same pipeline as the agentic equations, which supplies their marginalized coefficients and evidence; selecting them by $\log Z_\mathrm{cross}$ instead of the mean squared error improves the best equation of both symbolic-regression searches (App.~\ref{app:ablation_sr}).

In Fig.~\ref{fig:heldout_losses}, we break the log-evidence and both losses down by held-out suite; App.~\ref{app:heldout_fits} shows the held-out fits.
In IllustrisTNG, Astrid and Swift-EAGLE, the rank~1 equation, the best seed form and halo-model symbolic regression differ in log-evidence by at most 0.9~nats per box.
The differences between these equations therefore come from the SIMBA suite.
The second varying coefficient, $E$, raises the SIMBA log-evidence of the rank~1 equation by 9.4~nats per box and barely changes the other suites.
The zero-shot loss does not depend on the number $M$ of marginalized coefficients, because the zero-shot prediction uses the mean of the fold prior.
Adaptation lowers the loss of the rank~1 equation in every suite, most in SIMBA, from 192 to 17.8.
The refit relation of \citet{vanDaalen_2020} has the largest losses in every suite.

Over all held-out boxes, the zero-shot loss of the random forest is close to that of the rank~1 equation, 58 against 55 (Fig.~\ref{fig:heldout_losses}).
The forest has a lower zero-shot loss than the rank~1 equation in IllustrisTNG and Swift-EAGLE and a higher loss in SIMBA and Astrid.
Unlike the forest, the rank~1 equation can be adapted to each box: fitting $k_1$ and $E$ lowers its loss from 55 to 7.8.
A random forest has no such parameters.
Its prediction is an average of training boxes, and the thousands of split thresholds and leaf values that set it neither map onto the directions in which simulators differ nor have a prior from the training suites.
Refitting it to a held-out box, which provides 16 correlated $k$-bins, is therefore underdetermined.
The same holds for neural networks unless they are built with a few simulator-dependent latent parameters, the role that the marginalized coefficients play in our equations.

The log-evidence rewards equations whose coefficients transfer between suites, not the best fit to each box.
The best seed form fits Astrid and Swift-EAGLE with a lower adapted loss than the rank~1 equation but ranks 50th (Table~\ref{tab:results}).
In SIMBA, its log-evidence lies 10~nats per box below that of the rank~1 equation (Fig.~\ref{fig:heldout_losses}).

The agentic loop also outranks the non-agentic searches of App.~\ref{app:ablation} (Table~\ref{tab:ablation_cfit}).
The best of them, an enumeration of equations built from the seed forms by a fixed grammar, lies 1.7~nats per box below the rank~1 equation, $3.8\,\sigma_\mathrm{fold}$.
Halo-model symbolic regression fits the other three suites slightly better than the rank~1 equation but fails in SIMBA, where its log-evidence lies 18.5~nats per box below that of the rank~1 equation (Fig.~\ref{fig:heldout_losses}).
Without the halo-model template, symbolic regression lies 11.4~nats per box below the rank~1 equation.

Outside SIMBA, simpler equations predict the held-out suites about as well as the rank~1 equation.
These include the best seed form, halo-model symbolic regression, the toy model of Sec.~\ref{subsec:toy_model} and the simplest agentic equation within $\sigma_\mathrm{fold}$ (rank~35).
The strong suppression in SIMBA separates them and requires the more complex form of the rank~1 family.

When we refit three coefficients per box for each model, the rank~1 equation also fits better than BCemu~\citep{Giri_2021} and the relation of \citet{vanDaalen_2020} in every suite (App.~\ref{app:vanDaalen&BCemu_comparison}).
Its median error in $P(k)$ is 1.0\%, against 1.5\% for both literature models.

Finally, the ranking depends little on the population prior.
Under a flat prior, the scores have a rank correlation of 0.86 with those under the Gaussian prior.
The top equations stay within $\sigma_\mathrm{fold}$ of each other under both priors (App.~\ref{app:dependence_prior}).

\begin{figure*}[htbp]
  \centering
  \includegraphics[width=\textwidth]{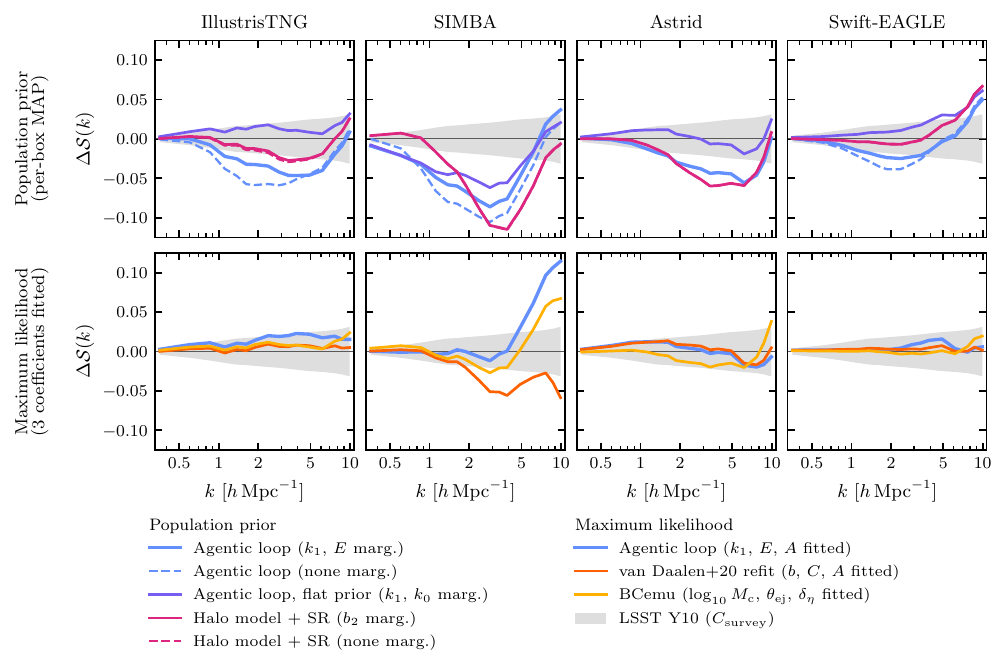}
  \caption{\textbf{Residuals $\Delta\mathcal{S}=\mathcal{S}_\mathrm{model}-\mathcal{S}_\mathrm{hydro}$ for a typical held-out box of each suite} (columns). A residual within the gray band, the LSST Y10 error, is smaller than the survey error at that $k$. Top: adapted fits (solid) of the rank~1 equation under the Gaussian and the flat population prior and of halo-model symbolic regression, and zero-shot predictions (dashed). The legend names the coefficients that vary in each model, as defined in Table~\ref{tab:results} and App.~\ref{app:vanDaalen&BCemu_comparison}. Adaptation brings the rank~1 equation closer to the data than its zero-shot prediction in nearly every suite. Bottom: three coefficients of each model fitted to the box by maximum likelihood, without a prior and with one more free coefficient than in the top row. At this same number of free coefficients, we compare the rank~1 equation with the refit relation of \citet{vanDaalen_2020} and BCemu. Every model then stays close to the LSST error outside SIMBA. Widening the prior and freeing more coefficients can thus improve the rank~1 equation further, at the cost of weaker constraints on cosmology.}
  \label{fig:heldout_median}
\end{figure*}

Figure~\ref{fig:heldout_median} collects these comparisons for one typical box of each held-out suite, the box closest to the median of $\mathcal{S}(k\simeq10\,h\,\mathrm{Mpc}^{-1})$ among the boxes inside the BCemu domain.
In SIMBA, this box is an outlier, so we show instead the box, among the 15 closest to the median, whose zero-shot and adapted losses lie closest to the medians of the suite.
Under the population prior (top row), adapting $k_1$ and $E$ reduces the residual of the zero-shot prediction in IllustrisTNG, SIMBA and Swift-EAGLE; in Astrid, the prior mean is already close to the data.
In SIMBA, the single marginalized coefficient of halo-model symbolic regression leaves a residual of 0.11 in $\mathcal{S}$ near $k\approx3\,h\,\mathrm{Mpc}^{-1}$.
When three coefficients are fitted to the box by maximum likelihood, without a prior (bottom row), the residuals of all three models stay within about 0.04 in IllustrisTNG, Astrid and Swift-EAGLE, comparable to the LSST Y10 error.
In SIMBA, all three depart from the data above $k\approx3\,h\,\mathrm{Mpc}^{-1}$, where the errors are large and strongly correlated (App.~\ref{app:vanDaalen&BCemu_comparison}).

\begin{table*}[htbp]
  \centering
  \footnotesize
  \setlength{\tabcolsep}{3pt}
  \caption{\textbf{Selected equations,} ranked by $\log Z_{\mathrm{cross}}$ among the 70 candidate equations (65 from the agentic loop and five seed forms). The top rows show the best equation of each of the five best structural families, the simplest equation within $\sigma_\mathrm{fold}$ of the rank~1 equation and the best seed form; equations that differ only in numerical constants, in a prior range or in the fixed high-$k$ term form one family. The rank~35 equation has 28 fewer operators, variables and constants than the rank~1 equation [Eq.~\eqref{eq:rank1}] and lies $0.92\,\sigma_\mathrm{fold}$ below it. The bottom rows show the best equations of unconstrained and halo-model symbolic regression (PySR) and the refit relation of \citet{vanDaalen_2020}. $\Delta\log Z_{\mathrm{cross}}$ (relative to the rank~1 equation) and $\sigma_\mathrm{fold}$ are in nats per held-out box; $M$ is the number of marginalized coefficients; $L_0$ and $L_\mathrm{MAP}$ are the zero-shot and adapted losses (Sec.~\ref{subsec:cross_suite_selection}), averaged over the boxes of each suite and then over the suites. All quantities use $C_\mathrm{fit}$ (App.~\ref{app:cfv}); symbols are defined in Sec.~\ref{subsec:data} and below Eq.~\eqref{eq:rank1}.}
  \label{tab:results}
  \begin{tabular}{r l c l r r r r}
    \toprule
    Rank & Functional form & $M$ & Marginalized & $\Delta\log Z_{\mathrm{cross}}$ & $\sigma_\mathrm{fold}$ & $L_0$ & $L_\mathrm{MAP}$ \\
    \midrule
    1 & \parbox[t]{0.55\textwidth}{\raggedright $\mathcal{S} = -D\,\allowbreak W_{4}(u)\,\allowbreak (A+1.15\,\allowbreak V_{1}(u))+(E\,\allowbreak \fcosmic-C\,\allowbreak D^{3}/\fcosmic^{2})\,\allowbreak x^{2}/(1+x^{6})^{1/3}-0.72\,\allowbreak D\,\allowbreak q^{1/2}\,\allowbreak V_{1}((k/5)^{4})$\newline {\scriptsize $p=5$}} & 2 & $k_1$, $E$ & $+0.000$ & 0.45 & 55.3 & 7.85 \\
\addlinespace[2pt]
9 & \parbox[t]{0.55\textwidth}{\raggedright $\mathcal{S} = -D\,\allowbreak W_{4}(u)\,\allowbreak (A+1.15\,\allowbreak V_{1}(u))+(E\,\allowbreak \fcosmic\,\allowbreak (\sigma_8/0.8)^{1/2}-C\,\allowbreak D^{3}/\fcosmic^{2})\,\allowbreak x^{2}/(1+x^{6})^{1/3}-0.55\,\allowbreak D\,\allowbreak V_{1}((k/5)^{4})$\newline {\scriptsize $p=5$}} & 2 & $k_1$, $E$ & $-0.085$ & 0.44 & 56.6 & 7.83 \\
\addlinespace[2pt]
14 & \parbox[t]{0.55\textwidth}{\raggedright $\mathcal{S} = -D\,\allowbreak W_{4}(u)\,\allowbreak (A+1.15\,\allowbreak V_{1}(u))+E\,\allowbreak \fcosmic\,\allowbreak x^{2}/(1+x^{6})^{1/3}-C\,\allowbreak D^{3}\,\allowbreak (1.2\,\allowbreak x)^{2}/(\fcosmic^{2}\,\allowbreak (1+(1.2\,\allowbreak x)^{6})^{1/3})$\newline {\scriptsize $p=5$}} & 2 & $k_1$, $k_0$ & $-0.177$ & 0.58 & 82.5 & 7.96 \\
\addlinespace[2pt]
21 & \parbox[t]{0.55\textwidth}{\raggedright $\mathcal{S} = -D\,\allowbreak W_{4}(u)\,\allowbreak (0.6\,A/q+1.15\,\allowbreak V_{1}(u))+(E\,\allowbreak \fcosmic-C\,\allowbreak D^{3}/\fcosmic^{2})\,\allowbreak x^{2}/(1+x^{6})^{1/3}-0.83\,\allowbreak D\,\allowbreak V_{1}((k/5)^{4})$\newline {\scriptsize $p=5$}} & 2 & $k_1$, $E$ & $-0.298$ & 0.64 & 62.3 & 8.02 \\
\addlinespace[2pt]
22 & \parbox[t]{0.55\textwidth}{\raggedright $\mathcal{S} = -D\,\allowbreak W_{4}(u)\,\allowbreak (A+1.15\,\allowbreak V_{1}(u))+(E\,\allowbreak (\fcosmic+f_b)/2-C\,\allowbreak D^{3}/\fcosmic^{2})\,\allowbreak x^{2}/(1+x^{6})^{1/3}$\newline {\scriptsize $p=5$}} & 2 & $k_1$, $E$ & $-0.301$ & 0.47 & 67.1 & 8.09 \\
\addlinespace[2pt]
35 & \parbox[t]{0.55\textwidth}{\raggedright $\mathcal{S} = -D\,\allowbreak W_{4}(u)\,\allowbreak (A+V_{1}(u))+(E\,\allowbreak \fcosmic-C\,\allowbreak D)\,\allowbreak x^{2}/(1+x^{4})^{1/2}$\newline {\scriptsize simplest within $\sigma_\mathrm{fold}$ of rank~1, $p=5$}} & 2 & $k_1$, $E$ & $-0.415$ & 0.57 & 60.5 & 8.57 \\
\addlinespace[2pt]
50 & \parbox[t]{0.55\textwidth}{\raggedright $\mathcal{S} = -D\,\allowbreak W_{3}(k\,\allowbreak D^{1/2}/k_0)\,\allowbreak (A+B\,\allowbreak V_{1}(k\,\allowbreak D^{1/2}/k_0))+(E\,\allowbreak f_b-C\,\allowbreak D)\,\allowbreak W(x)$\newline {\scriptsize best seed form, $p=6$}} & 2 & $k_0$, $A$ & $-2.469$ & 1.66 & 59.9 & 9.29 \\
\addlinespace[2pt]
\midrule
-- & \parbox[t]{0.55\textwidth}{\raggedright $\mathcal{S} = -A_0\,D\,\dfrac{(b_1/\sigma_8-k)^{4}}{(q\,e^{-\fcosmic}+k)^{4}}$\newline {\scriptsize Symbolic regression (PySR), $p=2$}} & 1 & $b_1$ & $-11.375$ & 6.35 & 83.3 & 28.77 \\
\addlinespace[2pt]
-- & \parbox[t]{0.55\textwidth}{\raggedright $\mathcal{S} = -A_0\,D\,\dfrac{k^{2}e^{2\lambda}}{1+k^{2}e^{2\lambda}}$, $\lambda=\fcosmic-b_1 q+b_2$\newline {\scriptsize Halo-model symbolic regression (PySR), $p=3$}} & 1 & $b_2$ & $-4.105$ & 2.77 & 65.4 & 16.33 \\
\addlinespace[2pt]
-- & \parbox[t]{0.55\textwidth}{\raggedright $\mathcal{S} = -A\,k^{a}\,\dfrac{2^{a}+2^{b}c^{\,b-a}}{1+c^{\,b-a}k^{a-b}}\,e^{d\,(1-D/\fcosmic)}$, $c=C\,(1-D/\fcosmic)$\newline {\scriptsize van Daalen+20 (refit), $p=5$}} & 1 & $b$ & $-27.975$ & 11.11 & 902.3 & 56.10 \\
\addlinespace[2pt]
    \bottomrule
  \end{tabular}
\end{table*}

\begin{table}[t]
  \centering\small
  \caption{\textbf{Promotion ladder of the rank~1 equation with $C_\mathrm{fit}$,} in nats per held-out box. The gain is relative to the last promoted model; we promote a coefficient when its gain exceeds $\sigma_\mathrm{fold}$ of the simpler model.\label{tab:ladder_cfit}}
  \begin{tabular}{lrrc}
    \toprule
    Varying coefficients & $\log Z_{\mathrm{cross}}$ & Gain & Promoted \\
    \midrule
    none & $21.522$ & -- & yes \\
$k_1$ & $40.615$ & 19.093 & yes \\
$k_1$, $E$ & $43.054$ & 2.438 & yes \\
    \bottomrule
  \end{tabular}
\end{table}

\section{Discussion}\label{sec:discussion}

To interpret the equations proposed by the agents, we first derive a grammar for matter power suppression from the halo model.
Next, we develop a toy model of the one-halo term that includes feedback, as in Refs.~\citep{Giri_2021, Pandey_2023}, and compare it term by term with the top-ranked equation of Sec.~\ref{sec:results}. We give the longer derivations in App.~\ref{app:grammar_details}.

\subsection{Developing the grammar from the halo model}
\label{subsec:grammar}
On the scales we consider, $0.3\lesssim k\le10\,h\,\mathrm{Mpc}^{-1}$, the one-halo term dominates the matter power spectrum. In the halo model~\citep{Seljak_2000,Cooray_2002,Asgari_2023}, a halo of mass $M$ contributes $P_{1h} \propto M^2|\tilde{u}(k)|^2$, where $\Tilde{u}(k) = \tfrac{1}{M}\int d^3r \rho(r)\exp(-i\mathbf{k}\cdot\mathbf{r})$ is the normalized density profile in Fourier space. We treat feedback as a perturbation $\rho \rightarrow \rho + \delta\rho$ of the matter distribution of the halo, which changes the profile by $\delta\Tilde{u}$. If the dark-matter-only halo has $\Tilde{u}_\mathrm{DMO} \simeq 1$ on the scales of rearrangement, Eq.~\eqref{eqn:Pk_suppression} gives 
\begin{equation}
    \mathcal S \simeq f_{1h}(k)[2\delta \Tilde{u} + \delta \Tilde{u}^2]
    \label{eq:S_k_u_k}
\end{equation}
where $f_{1h} = P_{1h} / (P_{1h} + P_{2h})$ approaches unity above $k \simeq 1\,h\,\mathrm{Mpc}^{-1}$. For group-scale halos, $\Tilde{u}_\mathrm{DMO}$ of a Navarro--Frenk--White profile stays near unity for $k\lesssim2\,h\,\mathrm{Mpc}^{-1}$ but falls to 0.2--0.7 at $k=10\,h\,\mathrm{Mpc}^{-1}$~\citep{Cooray_2002}; on these scales, $\delta\Tilde{u}$ in Eq.~\eqref{eq:S_k_u_k} stands for $\delta\Tilde{u}/\Tilde{u}_\mathrm{DMO}$, and the fitted amplitudes absorb the factor $1/\Tilde{u}_\mathrm{DMO}$. For a population of halos, $\delta\Tilde{u}$ is the average over halo masses, weighted by $M^2n(M)\Tilde{u}^2$; group-scale halos dominate this average in a $25\,h^{-1}\,\mathrm{Mpc}$ box. Feedback redistributes matter without creating or destroying it, and its forces are internal to the halo, so it conserves both the mass and the center of mass of the halo. A Taylor expansion of $\delta\Tilde{u}$ for $kr \ll 1$ (App.~\ref{app:grammar_details}) then gives the leading term,
\begin{equation}
    \mathcal S \simeq -\dfrac{k^2}{3}\sum_i m_i\Delta\langle r^2\rangle_i 
    \label{eq:suppression_empirical}
\end{equation}
where component $i$ has a mass fraction $m_i$ that changes the root-mean-square radius by $\sqrt{\Delta\langle r^2\rangle_i}$. Here, we have re-derived the large-scale limit~\citep{Mohammed_2014,Lewandowski_2015} and the mass-momentum conditions that we imposed as a physical requirement of the agentic equation form. At high $k$, the condition $|\delta\Tilde{u}| \leq \sum_i m_i$ bounds the suppression.
To describe a displacement at all $k$, we give the displaced mass a simple profile $\rho_R$ of radius $R$ [Eq.~\eqref{eq:normalized_profile}], which gives the window function $W(kR) = 1 - \Tilde{u}_R(k) = k^2R^2/(1+k^2R^2)$. This window satisfies the quadratic limit for $kR \ll 1$ ($W \rightarrow k^2R^2$) and boundedness for $kR \gg 1$ ($W \rightarrow 1 - (kR)^{-2}$).
Hence, $W(kR)$ is the change of $\Tilde{u}$ when a unit mass at the halo center spreads into the profile $\rho_R$ of radius $R$.
A mass fraction $m$ that moves from a profile of radius $R_\mathrm{from}$ to one of radius $R_\mathrm{to}$ changes the profile by, 
\begin{equation}
    \delta\Tilde{u} = m[W(kR_\mathrm{from}) - W(kR_\mathrm{to})] \label{eq:W_rearrangement}
\end{equation}
Every term that contributes to the matter power spectrum originates from a rearrangement of matter as defined in Eq.~\eqref{eq:W_rearrangement}. 
Any mass that falls toward the center of the galaxy enhances the power, and any mass ejected outward suppresses it. 
Steeper window functions, such as $W_n = W^{n/2}$, are also allowed. A window with $n > 2$ also follows from the Taylor expansion that leaves the variance $\langle r^2 \rangle$ unchanged. 
A term with $n > 2$ describes a rearrangement inside the halo rather than a net outward displacement of mass. 
The rank~1 equation contains two terms that grow as $k^4$: the $u$ term and $-0.72\,D\,q^{1/2}\,V_1[(k/k_\ast)^4]$. The second term saturates above $k_\ast = 5\,h\,\mathrm{Mpc}^{-1}$, a scale of $0.2\,h^{-1}\,\mathrm{Mpc}$. This scale lies inside the radius $R_\mathrm{200c} \simeq 0.28$--$0.75\,h^{-1}\,\mathrm{Mpc}$ of group-scale halos, which encloses 200 times the critical density. The window of the second term, $V_1(v^4) = v^4/(1 + v^4)$, also rises as $k^4$ and saturates at unity, but it turns over more sharply than $W_4$; both windows describe a rearrangement, and their exact shapes are choices of the agents. By Eqs.~\eqref{eq:S_k_u_k} and~\eqref{eq:W_rearrangement}, each amplitude equals $2f_{1h}m$, where $m$ is the displaced mass fraction. 
When the displaced mass is the measured deficit, $m = D$, the coefficient of $D$ must be close to 2. 
Each feature of the suppression function enters as a mass fraction of the halo.

Simple physical arguments set how the radii of these displacements scale with the deficit (App.~\ref{app:grammar_details}).
If feedback gives the ejected gas a specific energy $\epsilon$, and the expelled mass grows with $\epsilon$ as in an energy-driven outflow~\citep{Dekel_1986}, the reach of the ejected gas follows the retention law $R_\mathrm{ej}^2 \propto (1-q)/q = D/f_b$.
The rank~1 equation [Eq.~\eqref{eq:rank1}] uses this scaling exactly, in $u = kR_u$, where $R_u = (D/f_b)^{1/2}/k_0$.
Its window, however, is $W_4$, which has no $k^2$ term; the $u$ term therefore rearranges mass without changing $\langle r^2\rangle$ at leading order.
If feedback instead heats or clears the gas at the halo center, the resulting core has a radius that grows almost linearly with the deficit. The rank~1 equation uses $R_x = \tilde{D}^{3/4}/k_1$ in $x = kR_x$, and its window, $x^2/(1 + x^6)^{1/3}$, matches the window of a Gaussian profile, the profile of the ejected gas in baryonification~\citep{Schneider_2015}.
The $x$ term carries the net outward displacement of the rank~1 equation, because it is the only term that grows as $k^2$ on large scales.
Its amplitude, $E\,\fcosmic - C\,D^3/\fcosmic^2$, is negative: $E < 0$ in every fold, and the fold mean $E \simeq -0.30$ is close to $-(1-q)$ for a typical box, so $E\,\fcosmic \simeq -D$.
The $x$ term therefore moves a mass of order the deficit outward, to a root-mean-square radius comparable to $R_\mathrm{200c}$ outside SIMBA and several megaparsecs in SIMBA (Sec.~\ref{subsec:toy_model}).
The rank~1 equation has no separate term for the response of the dark matter or for the condensation of gas into stars. Each of its terms describes the total displaced mass, gas and dark matter together, and condensation enters through the sign of $E$, which turns positive in 3--22\% of the boxes of each suite when we fit the rank~1 equation to each box without a prior (App.~\ref{app:vanDaalen&BCemu_comparison}).

\subsection{A toy model from the grammar}\label{subsec:toy_model}

We now build the simplest model that follows from the grammar of Sec.~\ref{subsec:grammar}. Like the baryonification models of Refs.~\citep{Schneider_2015, Giri_2021, Pandey_2023}, it describes how feedback displaces mass.
The toy model states the assumptions behind the rank~1 equation [Eq.~\eqref{eq:rank1}] and gives each of its terms a physical interpretation. Because we pair each toy term with a term of the rank~1 equation, the comparison tests whether these assumptions reproduce the rank~1 equation, not whether they predict it independently. As in Eq.~\eqref{eq:W_rearrangement}, we describe the perturbation from the dark-matter-only profile as a sum of displacements, assuming $\Tilde{u}/\Tilde{u}_\mathrm{DMO} \approx 1$. The toy model rests on five assumptions. 

First, the displaced mass equals the measured deficit, so the near rearrangement and the inner rearrangement move a mass proportional to $D$. 
Second, the reach of the ejected gas follows the retention law, $R_\mathrm{ej} \propto (D/f_b)^{1/2}$. 
Third, the near rearrangement leaves $\langle r^2\rangle$ unchanged at leading order, so its window is $W_4$, which starts at $k^4$. Fourth, the gas that feedback moves far from the halo has a Gaussian profile of radius $R_\mathrm{far} \propto D^{3/4}$, as in baryonification~\citep{Schneider_2015}. 
The amplitude of this far ejection is the net of the outward and inward displacements on that scale. It has two parts: a share $\phi$ of the cosmic baryon fraction $\fcosmic$ and a share $\psi$ of the deficit. Fifth, feedback rearranges a mass $gD$ inside a fixed radius $R_\mathrm{in}$, again without changing $\langle r^2\rangle$. We therefore define the toy model as,
\begin{widetext}
    \begin{equation}
    \delta\Tilde{u}_\mathrm{toy} = -a\,D\,W_4(kR_\mathrm{ej}) - \left(\phi\,\fcosmic + \psi\,D\right)G(kR_\mathrm{far}) - g\,D\,W_4(kR_\mathrm{in}),\qquad G(y) = 1 - e^{-y^2},
        \label{eq:toy_model}
    \end{equation}
\end{widetext}
where $G$ is the window of a Gaussian profile, as $W$ is the window of the profile in Eq.~\eqref{eq:normalized_profile}. We compare the toy model with the rank~1 equation through $\mathcal{S}_\mathrm{toy} = 2\,\delta\Tilde{u}_\mathrm{toy}$, the linear term of Eq.~\eqref{eq:S_k_u_k} with $f_{1h} = 1$. This choice drops the cross terms between displacements, and the fitted amplitudes absorb $f_{1h}$. As for the fixed $k^4$ term of the rank~1 equation, we fix $g = 0.38$ and $R_\mathrm{in} = 0.21\,h^{-1}\,\mathrm{Mpc}$, so the toy model has five free coefficients: $a$, $\phi$, $\psi$ and the scales of $R_\mathrm{ej}$ and $R_\mathrm{far}$. Each term of the toy model has a counterpart in the rank~1 equation. The near rearrangement pairs with the $u$ term, the far ejection with the $x$ term, and the inner rearrangement with the fixed $k^4$ term. We do not derive the factor $\fcosmic$ of the far ejection; we adopt it because the $x$ term of the rank~1 equation scales with $\fcosmic$. The toy model has no separate condensation term $+c\,f_b\,W(kR_\mathrm{cond})$. When we fit such a term using the protocol of the loop, its coefficient becomes negative. The held-out boxes therefore do not support a separate inward displacement; a net inward displacement, such as condensation, enters instead through the sign of the far amplitude $\phi\,\fcosmic + \psi\,D$.

On large scales, $W_4$ starts at $k^4$, so the far ejection is the only term of the toy model that grows as $k^2$. As in the rank~1 equation, the far ejection carries the net outward displacement. The toy model makes three predictions. First, the near rearrangement and the inner rearrangement are negative, so both suppress the power. Second, the far ejection can change sign. It suppresses the power when the outward displacement dominates, $\phi\,\fcosmic + \psi\,D > 0$, and raises it above that of the dark-matter-only halo when the inward displacement dominates, as happens when feedback is weak. The sign of $\phi$ alone does not decide which. Third, the ejection radius grows as $(D/f_b)^{1/2}$ and the far radius as $D^{3/4}$. The rank~1 equation contains three further details that the toy model does not include: the growth of the ejection depth, $1.15\,V_1(u)$; the cube of the deficit in the far amplitude, $D^3/\fcosmic^2$; and the factor $q^{1/2}$ of the inner term. 

\begin{figure*}[t]
  \centering
  \includegraphics[width=\textwidth]{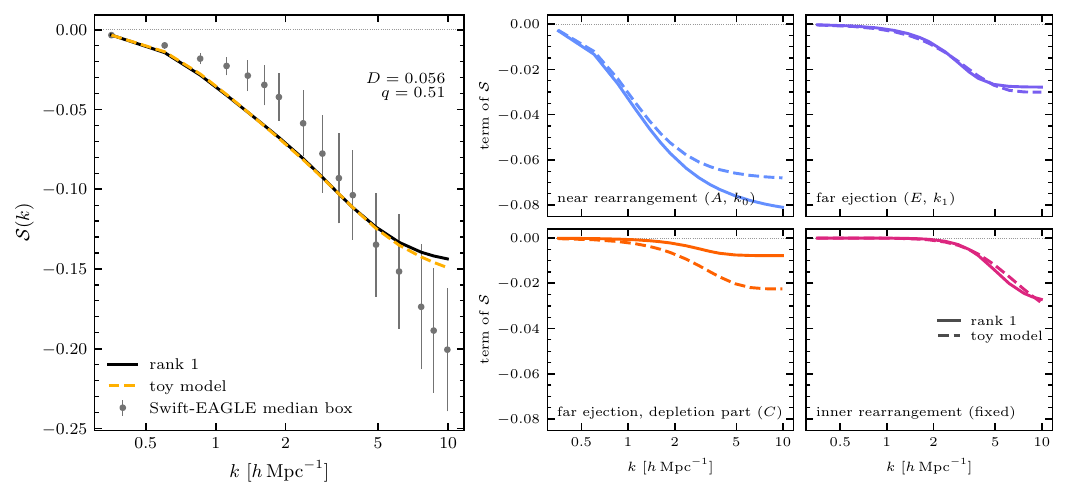}
  \caption{\textbf{Interpreting the rank~1 equation with a toy model, term by term, for the median held-out Swift-EAGLE box.} Solid lines show the rank~1 equation [Eq.~\eqref{eq:rank1}] and dashed lines the toy model [Eq.~\eqref{eq:toy_model}]. Left: $\mathcal{S}$ of the box (gray points; error bars from the finite-volume covariance of Swift-EAGLE alone) and the adapted fits of both models. Both fits lie within the $C_\mathrm{fit}$ error at every $k$; that error is 2--14 times the plotted error bars. Right: the matching terms, namely the near rearrangement, the two parts of the far ejection (proportional to $\fcosmic$ and to the deficit) and the inner rearrangement. Each toy term has the shape and sign of its rank~1 counterpart, but the amounts differ: the toy model shifts suppression from the near rearrangement to the deficit part of the far ejection, and the totals agree.}
  \label{fig:toy_terms}
\end{figure*}

We test the toy model against the rank~1 equation [Eq.~\eqref{eq:rank1}] term by term. 
For each held-out box, we evaluate the terms of the rank~1 equation at the fold means of its coefficients. For each suite, we fit the amplitude and the scale of each toy term to its rank~1 counterpart over all boxes of the suite; in this test, the far ejection has a single amplitude ($\phi = \psi$), and the inner rearrangement is fixed.
Each toy term, and their sum, stays within the LSST error $\sqrt{\mathrm{diag}\,C_\mathrm{survey}}$ of its counterpart at every $k$ in at least 94\% of the held-out boxes.
The three details of the rank~1 equation that the toy model omits therefore change $\mathcal{S}$ by less than the LSST error in most boxes.
Two features of the rank~1 equation are nevertheless required: a near-rearrangement window that starts at $k^4$, and a reach that follows the retention law rather than staying finite as $q \rightarrow 0$ (App.~\ref{app:grammar_details}).
Figure~\ref{fig:toy_terms} compares the two models term by term for the median held-out Swift-EAGLE box, whose $\mathcal{S}$ at $k = 9.9\,h\,\mathrm{Mpc}^{-1}$ is the median of all 938 boxes ($D=0.056$, $q=0.51$). We fit all five coefficients of each model to the box under the fold prior that holds Swift-EAGLE out.

The two coefficients that vary across suites, $k_1$ and $E$, both belong to the far ejection.
Through the conditional means of the other coefficients (App.~\ref{app:conditional_mean}), varying them also shifts $A$, $C$ and $k_0$, so the near rearrangement changes across suites as well.
Varying $k_1$ alone raises $\log Z_\mathrm{cross}$ by 19~nats per box, and varying $E$ as well adds 2.4~nats (Table~\ref{tab:ladder_cfit}).
The scale $k_1$ sets the reach of the far ejection, the root-mean-square radius $\sqrt{6}\,R_x = \sqrt{6}\,\tilde{D}^{3/4}/k_1$.
We fit $\{k_1, E, A\}$ to each held-out box without a prior, as in App.~\ref{app:vanDaalen&BCemu_comparison}.
The median reach is then $4.5\,h^{-1}\,\mathrm{Mpc}$ in SIMBA, against 0.3--$0.5\,h^{-1}\,\mathrm{Mpc}$ in the other three suites.
The larger reach in SIMBA agrees in direction with its larger baryon spread (Sec.~\ref{sec:results})~\citep{gebhardt2023cosmologicalbaryonspreadimpact}, although that spread is a different statistic.
The rank~1 equation captures the difference between the suites mostly through $k_1$.

\section{Conclusions}\label{sec:conclusions}

We learn an analytic equation together with a compact description of how simulators with different subgrid physics disagree, which serves as a prior for marginalizing over that physics.
An LLM agent proposes equations under physical constraints, a hierarchical Bayesian fit separates shared from simulator-dependent coefficients, and the held-out predictive evidence ranks the equations.
We demonstrate the approach on the baryonic suppression of the matter power spectrum in four CAMELS suites, as a worked example of a framework for finding one joint equation for several discrepant simulators.
Within each training suite, all boxes share one set of coefficients, so the observable inputs absorb the variation of the feedback parameters; across suites, the coefficient prior absorbs the differences between subgrid models.

The top-ranked equation depends on the halo baryon deficit $D$ through three terms: near rearrangement, far ejection and a fixed inner term.
Two coefficients vary across suites: the scale and the amplitude of the far ejection.
A toy model based on the halo model displaces baryons in three ways and reproduces each term within the LSST error in most held-out boxes.
The equation outranks symbolic regression and seed-grammar enumeration scored by the same pipeline, and it fits the held-out suites better than BCemu and the van Daalen relation.
The pipeline does not depend on the agent, and it also improves the equations found by symbolic regression.
A random forest reaches a similar zero-shot loss, but only the equation can be adapted to a new simulator through its few interpretable coefficients.

The marginalized coefficients also change how simulator differences enter the error budget.
A model trained on pooled simulators predicts their average, and their spread becomes an error that does not shrink as the data improve.
If the Universe lies between the simulators, an equation instead fits its coefficients to the data, so the uncertainty is set by the data rather than by the simulator spread.
The equation depends on the simulators only through its form and the coefficient prior, but it cannot capture physics that none of them include.

Our transfer tests measure robustness to the modeling choices that the four suites represent.
They cannot establish accuracy against reality when the simulators share missing physics.
The four first-generation suites at $z=0$ may not span the feedback of the real Universe, and their $25\,h^{-1}\mathrm{Mpc}$ volumes limit the halos and scales that they sample.
The largest errors remain in SIMBA, whose feedback spreads baryons the farthest.

In follow-up work, we will extend the model to higher redshifts.
Its coefficients and their prior must then describe the baryonic suppression over the redshifts that weak-lensing surveys probe.
Using this model, we will infer cosmological parameters in an end-to-end analysis that carries the learned coefficient prior through to survey data.
This analysis will test whether the marginalized coefficients keep the cosmological parameters unbiased.
The second-generation CAMELS boxes of $50\,h^{-1}\mathrm{Mpc}$, which provide eight times the volume~\citep{Genel_2026_CAMELS2}, will extend the range of halos and scales.

Many areas of physics rely on several codes that model the same processes with different subgrid prescriptions, such as the binary population synthesis codes of Sec.~\ref{subsec:stellar_progenitor}.
Wherever such codes disagree, a compact equation and a prior on its code-dependent coefficients let an analysis of data marginalize over the disagreement instead of choosing one code.
Because an agentic search costs little compared with the simulations it describes, the disagreement between simulators can become a quantified part of the error budget rather than an unmodeled systematic.

\begin{acknowledgments}
 We thank the organizers and reviewers of the Machine Learning and the Physical Sciences (ML4PS) Workshop for their comments on an earlier version of this paper. The authors acknowledge the use of Anthropic's Claude Opus 5 and 5.5 models for hypothesis generation, text editing, and figure formatting. D.W. gratefully acknowledges the Texas Advanced Computing Center (TACC) at The University of Texas at Austin for providing computational resources under allocations PHY26026 and PHY26029, and the computing staff of the Institute for Advanced Study for their support.
D.W. acknowledges support in the form of complimentary academic subscriptions from OpenAI (ChatGPT for Academic Researchers) and Anthropic (Claude for Scientists).
This work used NumPy~\citep{Harris_2020}, SciPy~\citep{Virtanen_2020}, Matplotlib~\citep{Hunter_2007}, SymPy~\citep{Meurer_2017}, pandas~\citep{McKinney_2010}, h5py, PyYAML, mpmath, scikit-learn~\citep{Pedregosa_2011}, PySR~\citep{Cranmer_2023}, CAMB~\citep{Lewis_2000}, CosmoCov~\citep{Krause_2017,Fang_2020}, BCemu~\citep{Giri_2021}, COSMIC~\citep{Breivik_2020} and dynesty~\citep{Speagle_2020}.
This work was supported by the National Science Foundation under Cooperative
Agreement 2421782 and the Simons Foundation award MPS-AI-00010515
(NSF-Simons AI Institute for Cosmic Origins - CosmicAI, \url{https://www.cosmicai.org/}). Some of the computations reported in this paper were performed using resources made available by the Flatiron Institute. The Flatiron Institute is supported by the Simons Foundation.
\end{acknowledgments}

\appendix

\section{Details of the two-stage fit}\label{app:two_stage_fit}
In this appendix, we give the expressions behind the Stage-1 and Stage-2 fits of Secs.~\ref{subsec:stage1_fit} and~\ref{subsec:stage2_fit}, and the conditional mean used in Sec.~\ref{subsec:cross_suite_selection}.

\subsection{Stage-1 fit}\label{app:stage1_details}
At a grid point $\boldsymbol{\eta}_g$, both the Gaussian prior on $\mathbf{a}$ and the likelihood of Eq.~\eqref{eq:stage1_likelihood} are exponentials of quadratic forms in $\mathbf{a}$, so their product is Gaussian in $\mathbf{a}$.
Expanding the quadratic forms $(\mathbf{y}_b-X_{bg}\mathbf{a})^\top C_{\rm fit}^{-1}(\mathbf{y}_b-X_{bg}\mathbf{a})$ and $(\mathbf{a}-\boldsymbol{\mu}_a)^\top\Sigma_a^{-1}(\mathbf{a}-\boldsymbol{\mu}_a)$ and collecting powers of $\mathbf{a}$ gives
\begin{equation}
\begin{split}
&\log\bigl[\mathcal{N}(\mathbf{a}\mid\boldsymbol{\mu}_a,\Sigma_a)\,p(\mathbf{y}\mid\mathbf{a},\boldsymbol{\eta}_g)\bigr]\\
&\quad= -\frac{1}{2}\bigl(\mathbf{a}^{\top}\Lambda_g\mathbf{a}-2\,\mathbf{q}_g^{\top}\mathbf{a}+\rho\bigr)+\mathrm{const},
\end{split}\label{eq:stage1_quadratic}
\end{equation}
where the constant contains only the normalizations of the two Gaussians, and the sufficient statistics collect the quadratic, linear and constant terms in $\mathbf{a}$,
\begin{equation}
\begin{split}
\Lambda_g &= \Sigma_a^{-1}+\sum_b X_{bg}^{\top}C_{\rm fit}^{-1}X_{bg},\\
\mathbf{q}_g &= \Sigma_a^{-1}\boldsymbol{\mu}_a+\sum_b X_{bg}^{\top}C_{\rm fit}^{-1}\mathbf{y}_b,\\
\rho &= \sum_b\mathbf{y}_b^{\top}C_{\rm fit}^{-1}\mathbf{y}_b+\boldsymbol{\mu}_a^{\top}\Sigma_a^{-1}\boldsymbol{\mu}_a,
\end{split}\label{eq:stage1_suffstats}
\end{equation}
where $X_{bg}=X_b(\boldsymbol{\eta}_g)$ is the design matrix at grid point $g$.
The precision matrix $\Lambda_g$ adds the information on $\mathbf{a}$ from the prior and from every realization, and $\mathbf{q}_g$ is the corresponding precision-weighted sum of the prior mean and the data.
Completing the square~\citep{IMM2005-03312, anderson2003introduction},
\begin{equation}
\begin{split}
&\mathbf{a}^{\top}\Lambda_g\mathbf{a}-2\,\mathbf{q}_g^{\top}\mathbf{a}+\rho\\
&\quad=(\mathbf{a}-\mathbf{m}_g)^{\top}\Lambda_g(\mathbf{a}-\mathbf{m}_g)+\rho-\mathbf{q}_g^{\top}\Lambda_g^{-1}\mathbf{q}_g,
\end{split}
\end{equation}
with $\mathbf{m}_g=\Lambda_g^{-1}\mathbf{q}_g$, shows that the posterior is $\mathbf{a}\mid\mathbf{y},\boldsymbol{\eta}_g\sim\mathcal{N}(\mathbf{m}_g,V_g)$ with $V_g=\Lambda_g^{-1}$.
The Gaussian integral over $\mathbf{a}$ contributes $(2\pi)^{n_a/2}\lvert\Lambda_g\rvert^{-1/2}$, which together with the normalizations of the prior and the likelihood gives the evidence at that grid point,
\begin{equation}
\begin{split}
\log Z_g &= -\frac{n_bn_k}{2}\log(2\pi)-\frac{n_b}{2}\log\lvert C_{\rm fit}\rvert\\
&\quad -\frac{1}{2}\log\lvert\Sigma_a\rvert-\frac{1}{2}\log\lvert\Lambda_g\rvert\\
&\quad -\frac{1}{2}\left(\rho-\mathbf{q}_g^{\top}\Lambda_g^{-1}\mathbf{q}_g\right).
\end{split}\label{eq:logZg}
\end{equation}

For a fixed grid of $n_g$ nonlinear-coefficient values with a discrete uniform prior, the suite evidence and normalized posterior weight of node $g$ are
\begin{equation}
\begin{aligned}
\log Z_s &= \log\sum_g \exp\bigl(\log Z_g\bigr)-\log n_g,\\
P_g &= \frac{\exp\bigl(\log Z_g\bigr)}{\sum_{g'}\exp\bigl(\log Z_{g'}\bigr)}.
\end{aligned}\label{eq:suite_evidence_weights}
\end{equation}
We place a uniform grid over $\boldsymbol{\eta}\in\mathbb{R}^{n_\eta}$, with spacing $\Delta\eta_j$ in coordinate $j$. Each coordinate is the logarithm of a positive scaling or an exponent itself, so the posterior is close to Gaussian. 
Writing $\mathbf{c}_g=(\mathbf{m}_g,\boldsymbol{\eta}_g)$, we pass the mean and full covariance of $\mathbf{c}_s=(\mathbf{a},\boldsymbol{\eta})$ from Stage~1 to Stage~2,
\begin{equation}
\begin{aligned}
\hat{\mathbf{c}}_s &= \sum_g P_g\,\mathbf{c}_g,\\
\widetilde{W}_s &= \sum_g P_g\Biggl[
\begin{pmatrix}
V_g & 0\\
0 & 0
\end{pmatrix}
+\bigl(\mathbf{c}_g-\hat{\mathbf{c}}_s\bigr)\bigl(\mathbf{c}_g-\hat{\mathbf{c}}_s\bigr)^{\top}
\Biggr].
\end{aligned}\label{eq:stage1_moments}
\end{equation}
The first term propagates uncertainty in the analytically marginalized linear coefficients within each grid node. The second propagates variation across nonlinear grid nodes, including correlations between the linear and nonlinear coefficients.
Equation~\eqref{eq:stage1_moments} is a discrete estimate and cannot resolve structure finer than the grid. When the posterior of a suite is narrower than one grid cell, nearly all of the weight $P_g$ falls on a single node and the nonlinear block of $\widetilde{W}_s$ collapses to zero, as if $\boldsymbol{\eta}$ were known exactly. We account for the finite grid resolution by treating the position of the posterior peak within its cell as uniformly distributed. A uniform distribution over an interval of width $\Delta\eta_j$ has variance $\Delta\eta_j^2/12$ (Sheppard's correction for grouped data~\citep{Sheppard_1897}), so we use the grid-corrected covariance
\begin{equation}
W_s = \widetilde{W}_s + Q,\qquad Q=\mathrm{diag}\Bigl(\underbrace{0,\ldots,0}_{n_a},\,\frac{\Delta\eta_1^2}{12},\ldots,\frac{\Delta\eta_{n_\eta}^2}{12}\Bigr),\label{eq:grid_correction}
\end{equation}
where $n_a$ is the number of linear coefficients. 
The linear coefficients carry no grid error because we integrate them analytically. The grid correction $Q$ is the same for every suite and is negligible when the posterior spans several grid nodes; it matters only when the grid is coarse compared with the posterior width, where it also keeps $W_s$ positive definite.

\subsection{Stage-2 fit}\label{app:stage2_details}
We place an inverse-Wishart prior on $\Sigma_{\rm suite}$ and a flat prior on $\boldsymbol{\mu}$,
\begin{equation}
\Sigma_{\rm suite} \sim \mathcal{IW}(\nu, \Psi),\quad \Psi = \diag(\mathrm{Var}_{s\in\mathcal{T}} \hat{\mathbf{c}}_s) + \dfrac{1}{N_\mathcal{T}}\sum_{s\in\mathcal{T}} W_s,\label{eq:stage2_prior}
\end{equation}
where the scale matrix $\Psi$ adds the variance of each Stage~1 coefficient across the training suites to their mean grid-corrected covariance, and $\nu$ is the number of degrees of freedom. 
We set $\nu=p+2$, which is the minimum value for which the mean of the inverse-Wishart distribution exists and sets the mean to $\Psi$.
The variance term of $\Psi$ is diagonal, so the prior takes correlations only from the fit covariances $W_s$; any further correlations in $\Sigma_{\rm suite}$ come from the data. We estimate $\boldsymbol{\mu}$ and $\Sigma_{\rm suite}$ by their maximum a posteriori (MAP) values. For fixed $\Sigma_{\rm suite}$, the MAP of $\boldsymbol{\mu}$ is the inverse-variance-weighted average of the suites, 
\begin{equation}
  \mu = \left(\sum_{s\in\mathcal{T}} (\Sigma_{\rm suite}+W_s)^{-1}\right)^{-1}\sum_{s\in\mathcal{T}} (\Sigma_{\rm suite}+W_s)^{-1}\hat{\mathbf{c}}_s.\label{eq:stage2_mu}
\end{equation}

\subsection{Conditional mean of the fixed coefficients}\label{app:conditional_mean}
For a held-out suite $S_j$, we set the coefficients $\mathbf{c}_{\bar{\mathcal{V}}}$ that do not vary across suites to their conditional mean given the varying coefficients $\mathbf{c}_{\mathcal{V}}$ under the Stage~2 Gaussian,
\begin{equation}
    \mathbf{c}_{\bar{\mathcal{V}}}=\boldsymbol{\mu}_{\bar{\mathcal{V}}}
    +\Sigma_{{\rm suite},\bar{\mathcal{V}}\mathcal{V}}
    \left[\Sigma_{{\rm suite},\mathcal{V}\mathcal{V}}\right]^{-1}
    \bigl(\mathbf{c}_{\mathcal{V}}-\boldsymbol{\mu}_{\mathcal{V}}\bigr).\label{eq:conditional_mean}
\end{equation}

\section{Model-discrepancy covariance}\label{app:model_discrepancy_cov}
The predictive covariance of Eq.~\eqref{eq:cfit} admits a model-discrepancy term, $C_{\rm disc}$, which represents the residual inadequacy of the analytic form.
In exploratory runs, a freely fitted $C_{\rm disc}$ grew until it dominated $C_{\rm fv}$.
It became an arbitrarily flexible variance that absorbed every failure of the model.
Because it also competed with $\Sigma_{\rm suite}$ for the residual between suites, it suppressed the signal that selects the varying coefficients.
In this work, we therefore set $C_{\rm disc}=0$.
All candidate forms are then scored on an identical likelihood, and no form can improve its score by inflating its own residual covariance.

We retain the term in the formalism because it has three uses beyond model selection.
First, we can estimate $C_{\rm disc}$ from held-out boxes of the training suites alone.
It then measures how far a form falls short of sample-variance accuracy when transfer between suites plays no role.
In the agentic loop, such an estimate can serve as a gate: a large $C_{\rm disc}$ shows that the search requires more flexible functional forms rather than more varying coefficients.
The held-out $\chi^2$ carries related information.
However, it mixes the inadequacy of the model within a suite with the failure of transfer between suites.
Comparing the residuals within and across suites separates the two.
Second, $C_{\rm disc}$ serves as a diagnostic: a form whose score depends on a large discrepancy term should be flagged rather than ranked.
Third, a $C_{\rm disc}$ calibrated within each suite can enter a downstream analysis as a theoretical-error covariance of the data~\citep{Audren:2012vy,Baldauf:2016sjb}.
This covariance complements the varying coefficients.
For linear coefficients, analytic marginalization is equivalent to adding the low-rank term $J\,\Sigma_{{\rm suite},\mathcal{V}\mathcal{V}}\,J^\top$ to the data covariance, where $J=\partial f/\partial\mathbf{c}_{\mathcal{V}}$; $C_{\rm disc}$ would supply the full-rank remainder.
Estimating $C_{\rm disc}$ within each suite avoids counting twice the variance that $\Sigma_{\rm suite}$ already carries.

\section{Held-out fits}\label{app:heldout_fits}

\begin{figure*}[htbp]
  \centering
  \includegraphics[width=\textwidth,height=0.8\textheight,keepaspectratio]{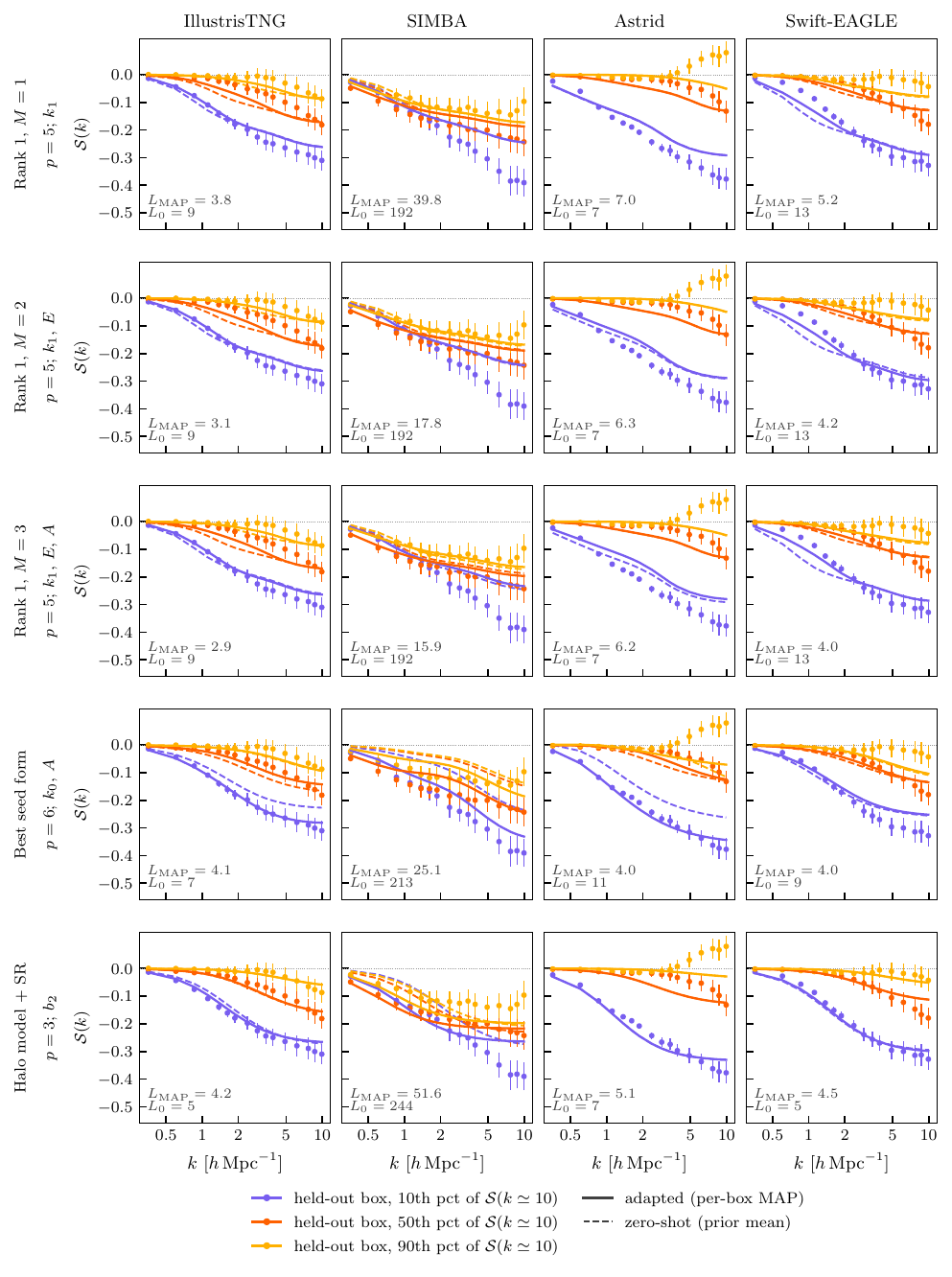}
  \caption{\textbf{Held-out fits of the equations of Table~\ref{tab:results}.} Rows show the rank~1 equation with $M=1$, 2 and 3 marginalized coefficients, the best seed form and halo-model symbolic regression; columns show the held-out suite. Each panel shows three boxes at the 10th, 50th and 90th percentiles of $\mathcal{S}(k\simeq10\,h\,\mathrm{Mpc}^{-1})$, with adapted fits (solid), which fit the marginalized coefficients to each box under the prior from the other three suites, and zero-shot predictions (dashed) at the mean of that prior; the losses are averaged over all boxes of the suite. After adaptation, the rank~1 equation follows the data outside SIMBA, and each added coefficient lowers its SIMBA loss.}
  \label{fig:heldout_fits}
\end{figure*}

We depict the held-out fits of the equations of Table~\ref{tab:results} in Fig.~\ref{fig:heldout_fits}. We show the rank~1 equation with one, two and three marginalized coefficients ($M=1$--3), the best seed form and halo-model symbolic regression, with one equation in each row and one held-out suite in each column. We compare the refit relation of \citet{vanDaalen_2020} with the rank~1 equation and BCemu in App.~\ref{app:vanDaalen&BCemu_comparison}. For each held-out suite, we choose three boxes at the 10th, 50th and 90th percentiles of $\mathcal{S}(k\simeq10\,h\,\mathrm{Mpc}^{-1})$ among the boxes inside the BCemu domain (App.~\ref{app:vanDaalen&BCemu_comparison}), so that each panel spans a strongly, a moderately and a weakly suppressed box. Figures~\ref{fig:literature_fits} and~\ref{fig:prior_fits} show the same boxes. We plot the data with error bars $\pm\sqrt{\mathrm{diag}\,C_{\mathrm{fv},j}}$. For every box, we show the adapted fit, which is the per-box MAP of the marginalized coefficients under the Stage~2 fold prior. The other coefficients stay at their conditional mean, Eq.~\eqref{eq:conditional_mean}. We also show the zero-shot prediction, which is the mean of that prior and uses no data from the held-out suite. In each panel, we report the adapted and zero-shot losses $L_\mathrm{MAP}$ and $L_0$ (App.~\ref{app:cfv}), averaged over all boxes of the held-out suite.

The adapted fits of the rank~1 equation with $M=2$ follow the data in IllustrisTNG, Astrid and Swift-EAGLE, with $L_\mathrm{MAP}=3.1$--6.3, and reach $L_\mathrm{MAP}=17.8$ in SIMBA. Each added coefficient lowers the SIMBA loss, from $L_\mathrm{MAP}=39.8$ at $M=1$ to 15.9 at $M=3$, and changes the loss in the other suites by at most 1.0. In Astrid, the weakly suppressed box turns positive above $k\approx4\,h\,\mathrm{Mpc}^{-1}$, which none of the equations follows, since every window saturates at high $k$. In IllustrisTNG, every equation underpredicts the depth of the strongly suppressed box above $k\approx5\,h\,\mathrm{Mpc}^{-1}$. The best seed form has a lower $L_\mathrm{MAP}$ than the rank~1 equation in Astrid and Swift-EAGLE, yet ranks 50th, because $L_\mathrm{MAP}$ counts only the residual at the per-box MAP, whereas $\log Z_\mathrm{cross}$ also counts the prior density of the fitted coefficients and the prior volume that they occupy (Sec.~\ref{subsec:cross_suite_selection}). The deficit comes from SIMBA, where the best seed form lies 10.1~nats per box below the rank~1 equation (Fig.~\ref{fig:heldout_losses}). A low adapted loss alone therefore does not give a high $\log Z_\mathrm{cross}$.

The zero-shot predictions show where the held-out suite differs from the training suites. The SIMBA suite differs most: $L_0$ is 192 for the rank~1 equation, and 213 and 244 for the best seed form and halo-model symbolic regression. In Astrid, the prior mean is already close to the data ($L_0=7$--11) for every equation. Halo-model symbolic regression has the lowest $L_0$ in IllustrisTNG, Astrid and Swift-EAGLE, but its single marginalized coefficient $b_2$ cannot recover SIMBA ($L_\mathrm{MAP}=51.6$), where it overpredicts the suppression of the weakly suppressed box.

\section{Finite-volume and survey covariances}\label{app:cfv}

\begin{figure*}[htbp]
  \centering
  \includegraphics[width=\textwidth]{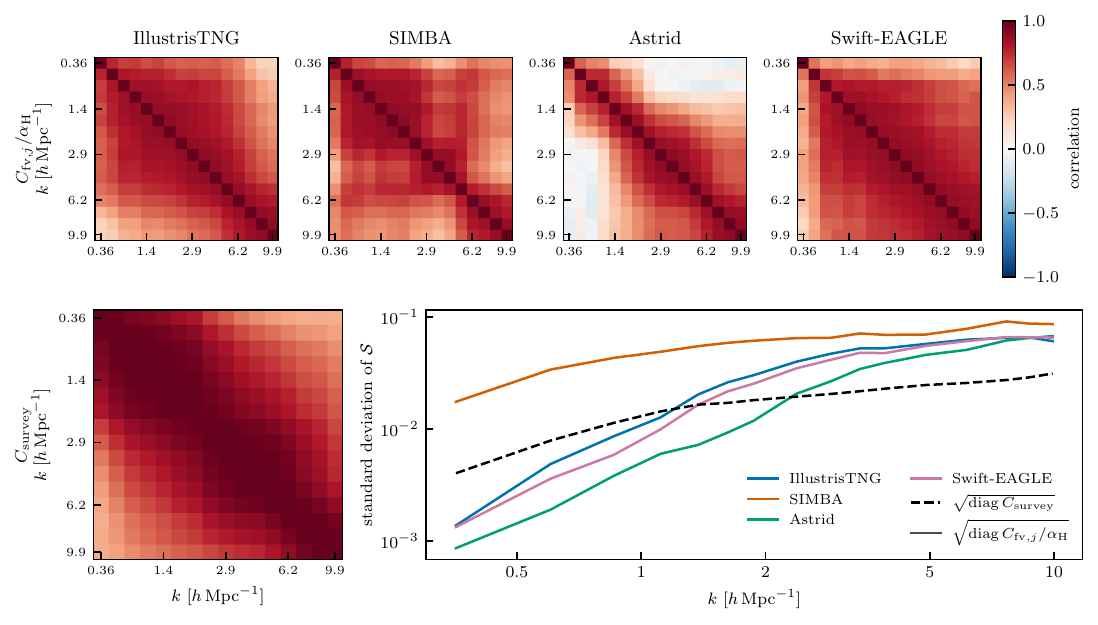}
  \caption{\textbf{Finite-volume and survey covariances.} Top: correlation matrices of $C_{\mathrm{fv},j}/\alpha_\mathrm{H}$ for each suite. Bottom left: correlation matrix of $C_\mathrm{survey}$, common to all suites. Bottom right: square roots of the diagonals of $C_{\mathrm{fv},j}/\alpha_\mathrm{H}$ (solid) and $C_\mathrm{survey}$ (dashed). Both covariances are strongly correlated across $k$. The survey error dominates on large scales and the finite-volume error on small scales, except in SIMBA, whose finite-volume error is the largest at every $k$.}
  \label{fig:cfv}
\end{figure*}

We depict the finite-volume covariance $C_{\mathrm{fv},j}$ and the survey covariance $C_\mathrm{survey}$ of each suite in Fig.~\ref{fig:cfv}.
We estimate $C_{\mathrm{fv},j}$ as the empirical $16\times16$ covariance of $\mathcal{S}$ over the 27 CV boxes of suite $j$, and shrink it by 10\% toward its diagonal~\citep{Pope_2008}.
We divide it by the Hartlap factor $\alpha_\mathrm{H}=(27-16-2)/26=0.346$, which corrects the inverse of a covariance that we estimate from only 27 boxes~\citep{Hartlap_2007}. Applying this factor after shrinkage is an approximation that we choose; another analysis can account for the noise of the estimated covariance differently, for example by marginalizing over it in the likelihood.
We forward-model the survey covariance $C_\mathrm{survey}$ in the parameter space of the BCemu emulator~\citep{Giri_2021}.
We compute the LSST Y10 cosmic-shear power spectra $C_\ell$~\citep{2018arXiv180901669T} at a fiducial cosmology and fiducial BCemu parameters, including the Gaussian and super-sample covariances~\citep{Takada_2013} of the $C_\ell$.
From the Fisher matrix of the five cosmological and three BCemu parameters, we marginalize over cosmology and combine the BCemu constraints with flat priors on the emulator domain.
The fiducial BCemu parameters are $\log_{10}M_\mathrm{c}=13$, $\theta_\mathrm{ej}=5$ and $\delta_\eta=0.225$, and the flat priors span $[11,15]$, $[2,8]$ and $[0.05,0.4]$.
We then propagate these constraints to $\mathcal{S}$ at $z=0$ in our 16 $k$-bins: $C_\mathrm{survey}=J\,\mathrm{Cov}[\boldsymbol{\theta}]\,J^\top$, where $\boldsymbol{\theta}$ are the three BCemu parameters, $\mathrm{Cov}[\boldsymbol{\theta}]$ is their covariance after marginalization and $J=\partial\mathcal{S}/\partial\boldsymbol{\theta}$ at the fiducial point. This covariance has rank three, one direction per BCemu parameter; it is our choice of survey model, and another analysis can forward-model the survey in the parameter space of a different baryonic model.
The resulting standard deviation of $\mathcal{S}$ is 0.4--3\%, whereas a free amplitude in each $k$-bin leaves $\mathcal{S}$ nearly unconstrained above $k\approx2\,h\,\mathrm{Mpc}^{-1}$.
Both terms are covariances of the residual $\Delta\mathcal{S}$, and we predict each box with its own dark-matter-only spectrum, so a Gaussian likelihood in $\mathcal{S}$ with these covariances is exactly the likelihood of $P_\mathrm{hydro}$.
For box $b$ of the held-out suite $S_j$, we compute the held-out likelihood, the per-box fits, $\chi^2_\nu$ and the losses $L_0$ and $L_\mathrm{MAP}$ with $C_\mathrm{fit}=\bar{C}_\mathrm{fv}/\alpha_\mathrm{H}+C_\mathrm{survey}$, where $\bar{C}_\mathrm{fv}$ is the mean of $C_{\mathrm{fv},s}$ over the three training suites.
The reduced chi-squared $\chi^2_\nu$ divides the summed $\chi^2$ of the boxes by their degrees of freedom, $16-M$ per box.
In Stage~1, we use $C_{\mathrm{fv},j}/\alpha_\mathrm{H}+C_\mathrm{survey}$ for suite $j$.

We find that the variance of $C_{\mathrm{fv},j}/\alpha_\mathrm{H}$ grows with $k$ in every suite, apart from small dips in the highest $k$-bins, and the diagonal ranges from $7.5\times10^{-7}$ (Astrid, $k=0.36\,h\,\mathrm{Mpc}^{-1}$) to $8.4\times10^{-3}$ (SIMBA).
The $k$-bins are strongly correlated: the median off-diagonal correlation is 0.50 for Astrid, 0.67 for SIMBA, 0.73 for IllustrisTNG and 0.74 for Swift-EAGLE.
Neighboring $k$-bins therefore do not carry independent information, so we use the full matrix rather than its diagonal.
Astrid differs from the other suites: its two lowest $k$-bins are weakly or negatively correlated with $k\gtrsim2\,h\,\mathrm{Mpc}^{-1}$.

The survey covariance grows with $k$ and is more strongly correlated than $C_{\mathrm{fv},j}$, with a median off-diagonal correlation of 0.85.
It exceeds $C_{\mathrm{fv},j}/\alpha_\mathrm{H}$ only on large scales, for $k\lesssim1$--$2\,h\,\mathrm{Mpc}^{-1}$ in IllustrisTNG, Astrid and Swift-EAGLE and at no $k$ in SIMBA.
On smaller scales, the finite-volume term dominates the covariance.

\section{Comparison with non-agentic search}\label{app:ablation}

To isolate the contribution of the agents to the equations we find, we compare the agentic loop with two non-agentic searches: symbolic regression~\citep{Cranmer_2023} and an enumeration of a fixed grammar built from the seed forms. We run every equation through the same pipeline as the agentic equations (Sec.~\ref{sec:formalism}), with the same physical requirements, input parameters, held-out suites and the covariance $C_\mathrm{fit}$ (App.~\ref{app:cfv}), so that only the way we find the equation changes.

\subsection{Comparison with symbolic regression}\label{app:ablation_sr}

The two validation tests differ in their constraints, search spaces and objectives.

In the first test, we pool data from all four suites and run unconstrained symbolic regression and symbolic regression within a halo-model template (halo-model symbolic regression). Symbolic regression returns only point estimates of the coefficients; the pipeline supplies the marginalized coefficients, the Stage~2 prior and the held-out evidence. We run the resulting equations through the pipeline and select them by the cross-suite log-evidence, as in the agentic loop but without the physical reinforcement from previous equations. In the unconstrained case, we restrict the operators to the fundamental arithmetic, exponentiation, and logarithms; 21 of the 23 equations found fail the physical requirements of the pipeline; we nevertheless score all 23 for comparison. We therefore also run symbolic regression within a halo-model template, $\mathcal{S} = W\!\left(k\,e^{-f(x)}\right) g\!\left(\frac{k}{k+1}, x\right)$, with the window $W$ defined below Eq.~\eqref{eq:rank1}. This template follows from the halo model: $g$ sets the mass that moves from the halo center into a profile of radius $e^{-f(x)}$ [Eq.~\eqref{eq:W_rearrangement}], as in baryonification models~\citep{Schneider_2015,Schneider_2019,Arico_2020,Schneider_2025}. We search over the functions $f$ and $g$ with the operators of the unconstrained case.

In the second test, we enumerate equations from a fixed grammar built only from the seed forms, $\mathcal{S} = -D\sum_{m\le2}A_m w_m W\!\left(k/(k_m s_m)\right)$, where we choose each weight $w_m$ from $\{1,\ \fcosmic,\ 1-\fcosmic,\ f_b\}$ and each scale modifier $s_m$ from $\{1,\ D^\beta,\ (1+\alpha D)^{-1},\ (\Omega_m/0.3)^{1/3}\}$, with shared or separate scales and amplitudes. We exclude every term that the agents first proposed, so that the grammar does not contain the agentic equations. This grammar gives 292 forms. We rank all of them by the cross-suite log-evidence without promoting any coefficient, and run the top 60 through the pipeline, close to the 65 new equations proposed in the agentic loop.

We compare the best equation of each validation test with the rank~1 equation in Table~\ref{tab:ablation_cfit}. All 19 equations of the halo-model case pass the physical requirements by construction, and all 60 grammar equations pass them as well. Selecting by $\log Z_\mathrm{cross}$ instead of the mean squared error improves the best equation of both symbolic-regression searches. Every validation test stays more than $3\,\sigma_\mathrm{fold}$ below the rank~1 equation: the seed-grammar enumeration by 1.70~nats per box ($3.8\,\sigma_\mathrm{fold}$), halo-model symbolic regression by 4.10 and unconstrained symbolic regression by 11.38. The best grammar equation improves on the best seed form, whereas the best halo-model equation lies below it. As for the agentic equations, we select the symbolic-regression equations by their score over all four held-out suites.

\begin{table*}[t]
  \centering\small
  \caption{\textbf{Comparison of the agentic loop with symbolic regression and seed-grammar enumeration, with $C_\mathrm{fit}$.} For each search, we report the number of equations we run through the pipeline, the best $\log Z_{\mathrm{cross}}$ in nats per held-out box, its difference $\Delta$ from the rank~1 equation, and $\chi^2_\nu$ and $L_\mathrm{MAP}$ of that equation. MSE and $\log Z$ selection denote selecting the equation by the mean squared error and by the cross-suite log-evidence. The last row is the best seed form. $\sigma_\mathrm{fold}$ of the rank~1 equation is 0.45~nats per box.}
  \label{tab:ablation_cfit}
  \setlength{\tabcolsep}{4pt}
\begin{tabular}{lrrrrr}
\toprule
Search & Equations & $\log Z_\mathrm{cross}$/box & $\Delta$ vs rank 1 & $\chi^2_\nu$ & $L_\mathrm{MAP}$ \\
\midrule
Agent loop & 65 & $43.054$ & $+0.000$ & 0.56 & 7.85 \\
Unconstrained symbolic regression, MSE selection & 1 & $22.599$ & $-20.455$ & 3.33 & 53.22 \\
Halo-model symbolic regression, MSE selection & 1 & $37.898$ & $-5.156$ & 1.19 & 17.83 \\
Unconstrained symbolic regression, $\log Z$ selection & 23 & $31.678$ & $-11.375$ & 1.92 & 28.77 \\
Halo-model symbolic regression, $\log Z$ selection & 19 & $38.949$ & $-4.105$ & 1.09 & 16.33 \\
Seed-grammar enumeration & 60 & $41.351$ & $-1.702$ & 0.71 & 9.97 \\
Best seed form & 1 & $40.584$ & $-2.469$ & 0.66 & 9.29 \\
\bottomrule
\end{tabular}
\end{table*}

\subsection{Comparison with literature models}\label{app:vanDaalen&BCemu_comparison}

We compare the rank~1 equation with two baryonic feedback models, the BCemu emulator~\citep{Giri_2021} and the van Daalen scaling relation~\citep{vanDaalen_2020}. We free three parameters in each model, so that only the functional forms differ. 
We use only the 2939 boxes whose $\fcosmic$ lies inside the BCemu domain, $[0.10, 0.25]$~\citep{Giri_2021}. 
We use the 2021 version of the emulator (BCemu2021), whose training set spans this range of $\Omega_b/\Omega_m$.
For the rank~1 equation [Eq.~\eqref{eq:rank1}], we fit $\{k_1, E, A\}$ to each held-out box.
For BCemu, we use the three-parameter model, which frees $\{\log_{10} M_\mathrm{c}, \theta_\mathrm{ej}, \delta_\eta\}$. 
For the van Daalen relation~\citep{vanDaalen_2020}, we free $\{b, C, A\}$.
For the toy model [Eq.~\eqref{eq:toy_model}], we free $\{R_\mathrm{far}, \phi, a\}$, the counterparts of $\{k_1, E, A\}$.
We fix the other coefficients at the median of their fits to the boxes of the training suites. 

\begin{figure*}[htbp]
  \centering
  \includegraphics[width=\textwidth]{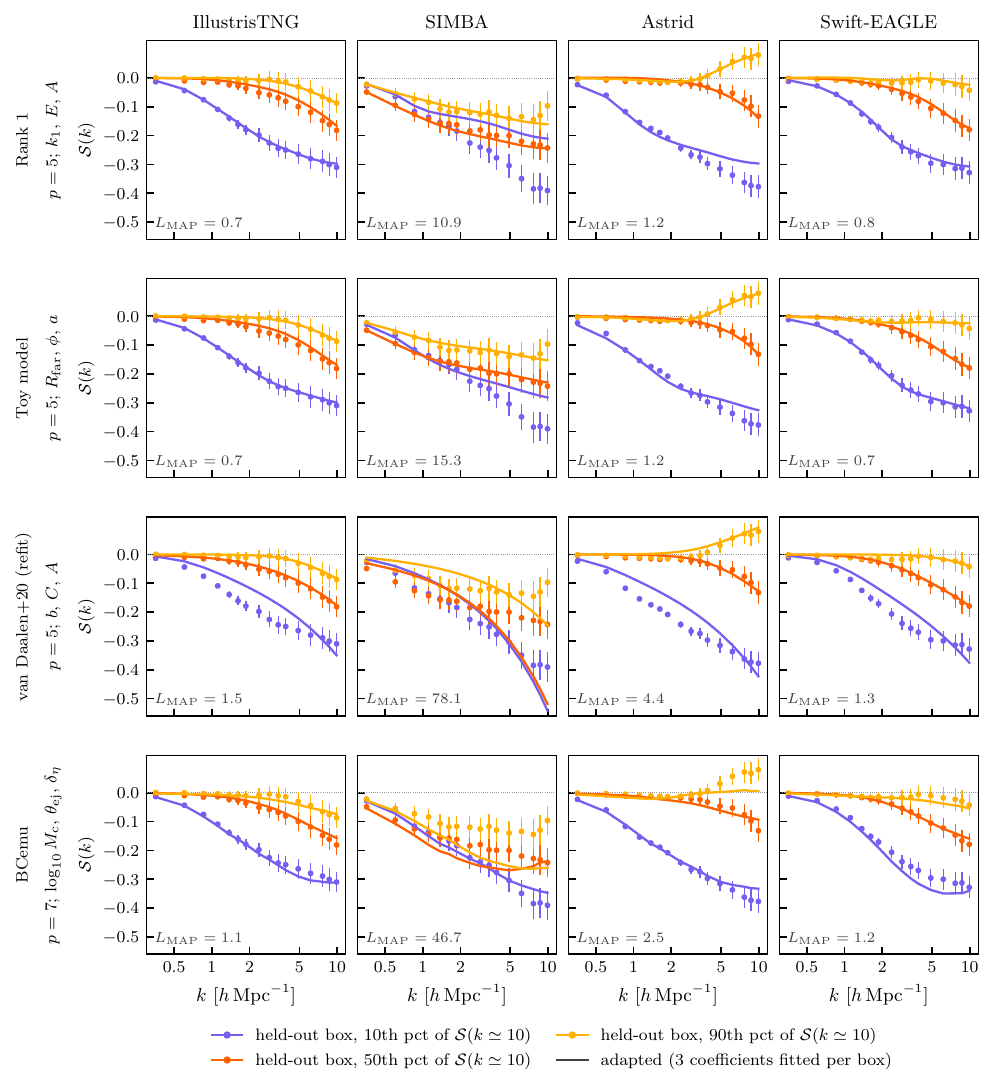}
  \caption{\textbf{Same as Fig.~\ref{fig:heldout_fits}, for the rank~1 equation, the toy model [Eq.~\eqref{eq:toy_model}], the refit relation of \citet{vanDaalen_2020} and BCemu,} with the three coefficients in the row labels fitted to each box \textit{without a prior}, and only boxes inside the BCemu domain (approximately $80\%$ of CAMELS boxes). The other coefficients of each model stay at the median of their fits to the boxes of the training suites. Because no prior ties the fits to the training suites, the figure compares how closely each functional form can match a single box, not how well its coefficients transfer between suites. The rank~1 equation fits better than both literature models in every suite, most clearly in SIMBA. The toy model fits as well as the rank~1 equation outside SIMBA, where its loss is 40\% higher.}
  \label{fig:literature_fits}
\end{figure*}

In Fig.~\ref{fig:literature_fits}, we show the fits for each of these four cases.
The agentic equation fits better than both literature models in every suite.
Over all boxes, its median fractional rms error in $P(k)$ is 1.0\%, against 1.5\% for both the van Daalen relation and BCemu.
The models differ most in SIMBA, where the median rms error is 3.0\% for the agentic equation, 8.7\% for the van Daalen relation and 6.4\% for BCemu.
The toy model of Sec.~\ref{subsec:toy_model} fits as well as the rank~1 equation outside SIMBA; its median rms error is 0.9\% over all boxes and 3.4\% in SIMBA.
We built it from the structure of the rank~1 equation, so this comparison tests how well it compresses that structure, not how it transfers to a new simulator.

The lowest-$k$ points, which have the smallest errors, set each fit.
At high $k$, the errors are larger and strongly correlated, so a fit can depart from the data there at a small cost in $L_\mathrm{MAP}$.
The fit of the agentic equation to the SIMBA box at the 10th percentile shows such a departure.

Many fits of the literature models lie at an edge of the allowed parameter range.
For BCemu, this range is the domain of the emulator; for the agentic equation and the van Daalen relation, we bound each linear coefficient by the range of its fits to the training suites.
Over all boxes, 9\% of the fits of the agentic equation lie at an edge, against 75\% for the van Daalen relation and 49\% for BCemu.
In SIMBA, BCemu places $\delta_\eta$ at an edge of its domain in most boxes.
We fit without a prior: each fit minimizes the loss within these bounds, which equals the maximum a posteriori fit under a flat prior on the same range.

\section{Dependence on prior distribution choice} \label{app:dependence_prior}

We test how our results depend on the population prior by rescoring every equation under the flat prior of Sec.~\ref{subsec:cross_suite_selection}. Under each prior, the promotion rule of Eq.~\eqref{eq:promotion_rule} selects its own set $\mathcal{V}$. We score the flat prior after the loop ends; the agents have no access to these scores.

\begin{figure*}[htbp]
  \centering
  \includegraphics[width=\textwidth]{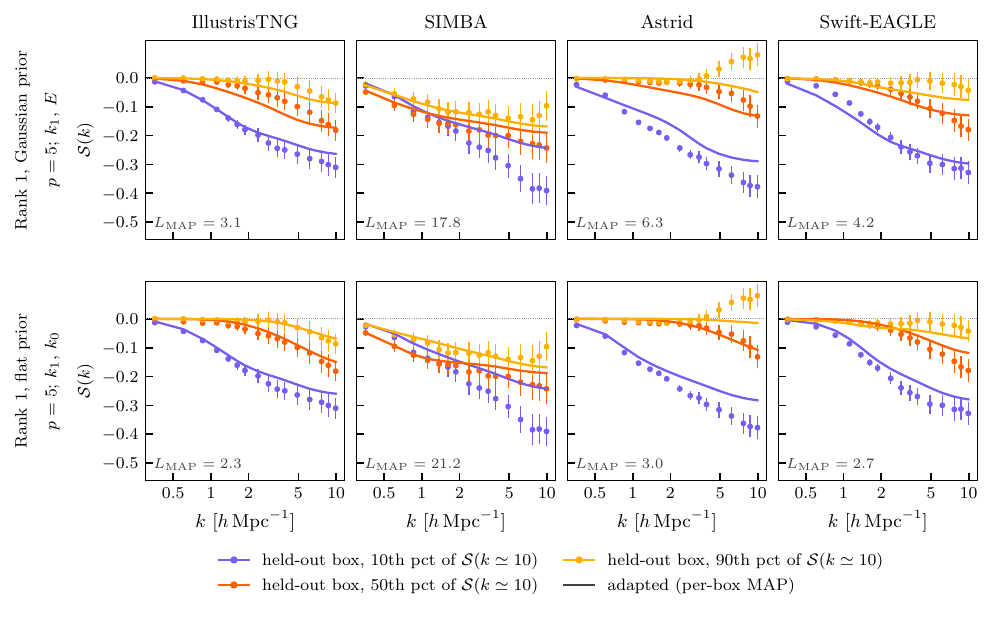}
  \caption{\textbf{Same as Fig.~\ref{fig:heldout_fits}, for the rank~1 equation under the Gaussian and the flat population prior,} which marginalize $\{k_1,E\}$ and $\{k_1,k_0\}$. The flat prior lowers the adapted loss in every suite except SIMBA, yet gives the rank~1 equation a slightly lower $\log Z_\mathrm{cross}$ because its coefficients occupy a larger prior volume.}
  \label{fig:prior_fits}
\end{figure*}

We show the held-out fits of the rank~1 equation under both priors in Fig.~\ref{fig:prior_fits}. Both priors promote $k_1$ first; the Gaussian prior then promotes $E$, whereas the flat prior promotes $k_0$. The flat prior lowers the adapted loss $L_\mathrm{MAP}$ in IllustrisTNG, Astrid and Swift-EAGLE, by up to a factor of 2, but raises it in SIMBA, from 17.8 to 21.2. In each suite, 28--40\% of the flat-prior fits lie at an edge of the prior range. The flat prior gives the rank~1 equation a lower $\log Z_\mathrm{cross}$, 42.96 against 43.05~nats per box, because the evidence also counts the prior volume that the marginalized coefficients occupy (Sec.~\ref{subsec:cross_suite_selection}).

The ranking of the equations changes little. Over the 70 candidate equations, the Spearman rank correlation between the scores under the two priors is 0.864. Only seven of these equations select the same set $\mathcal{V}$ under both priors. The seven equations in the top five under either prior lie within $\sigma_\mathrm{fold}$ of each other under both priors. Under the flat prior, the rank~1 equation places third, 0.019~nats per box below the top equation, against $\sigma_\mathrm{fold}=0.69$~nats per box. The top equation belongs to the family of the rank~1 equation; it differs from it only in the constant of the high-$k$ term and in the range of its nonlinear prior. Under the Gaussian prior, this variant lies 0.016~nats per box below the rank~1 equation, against $\sigma_\mathrm{fold}=0.45$~nats per box. The choice of prior therefore changes which second coefficient varies across suites, but not which equations rank at the top.

The two priors are limiting cases. The Gaussian prior is the strong limit: it assumes that the coefficients of a new simulator, or of the real Universe, scatter about the training suites as the training suites scatter about each other, with covariance $\Sigma_{\rm suite}$. The flat prior is the weak limit: it requires only that the coefficients lie within the range spanned by the training realizations. A strong prior rewards equations whose coefficients transfer between suites, but it pulls the adapted fits towards the training suites when a held-out suite lies outside them, as SIMBA does here. A weak prior reduces this pull, and with it $L_\mathrm{MAP}$, but pays for a larger prior volume in the evidence. Intermediate choices are also possible. One can inflate $\Sigma_{\rm suite}$ by a constant factor, or replace the Gaussian by a heavy-tailed distribution. For example, integrating $\Sigma_{\rm suite}$ over its inverse-Wishart posterior, instead of fixing it at its MAP value, gives approximately a multivariate Student-$t$ distribution for the coefficients of a new suite; its heavier tails penalize a held-out suite far from the training suites less than the Gaussian does. We leave a systematic study of such intermediate priors to future work.

\section{Physical scalings behind the grammar}\label{app:grammar_details}

We give here the derivations behind the grammar of Sec.~\ref{subsec:grammar} and the tests of the toy model that we summarize in the main text. A halo of mass $M$ has lost a baryonic mass $DM$ and kept a fraction $q$ of its cosmic share.

\textit{Leading term.} We Taylor expand the Fourier factor of $\delta\Tilde{u}$ for $kr \ll 1$,
\begin{equation}
    \delta \Tilde{u} = \dfrac{1}{M}\int d^3r \delta\rho  - \dfrac{i\mathbf{k}}{M}\cdot\int d^3r \delta \rho \mathbf{r} - \dfrac{k^2}{6M}\int d^3r \delta\rho r^2 + \order{k^4}
\end{equation}
after averaging over directions in the last term. Feedback redistributes matter without creating or destroying it, so the first term vanishes. Feedback forces are internal to the halo, so the center of mass stays fixed and the second integral vanishes. The leading term is hence Eq.~\eqref{eq:suppression_empirical}. We now assume a simplified normalized matter profile,
\begin{equation}
\begin{split}
    \rho_R(r) &= \dfrac{e^{-r/R}}{4\pi R^2r} \label{eq:normalized_profile}
\end{split}
\end{equation}
Its Fourier transform and radial variance are 
\begin{equation}
    \Tilde{u}_R(k) = \dfrac{1}{1 + k^2R^2},\qquad \langle r^2\rangle = 6R^2 \label{eq:tilde_u_profile}
\end{equation}
which gives the window function $W(kR) = 1 - \Tilde{u}_R(k)$ of Sec.~\ref{subsec:grammar}.

\textit{Ejection radius.} We can approximate the radius of the ejected gas by the following argument. 
Feedback gives the ejected gas a specific energy $\epsilon$, which sets its speed, $v \simeq \sqrt{2\epsilon}$. 
The ejection radius is proportional to this speed, $R_\mathrm{ej} \simeq vt_0$, where $t_0$ is of order Hubble time~\citep{Schneider_2015}. 
Hence, the ejection radius grows as the square root of the specific energy, $R_\mathrm{ej} \propto \sqrt{\epsilon}$.  
Gas that stays in the same halo gives the same square-root relation. In the inner harmonic potential of the halo, $V(r) \propto r^2$, so an orbit of energy $\epsilon$ has $\langle r^2\rangle \propto \epsilon$. 

The more energy per unit gas mass feedback injects into the system, the more gas escapes. 
We can assume that the mass expelled is proportional to the injected energy normalized by binding energy per unit mass, $e_*$, as in an energy-driven outflow~\citep{Dekel_1986}. The ratio of expelled to retained gas is then, 
\begin{equation}
    \dfrac{1 - q}{q} = \dfrac{\epsilon}{e_*}.
\end{equation}
From these two arguments, we obtain $R_\mathrm{ej}^2 \propto (1 - q)/q$. The rank~1 equation [Eq.~\eqref{eq:rank1}] uses this scaling exactly, in $u = kR_u$, where $R_u = (D/f_b)^{1/2}/k_0$ and $D/f_b = (1-q)/q$.
For a typical box ($D = 0.05$, $q \simeq 0.69$) and the fold mean $k_0 = 0.65\,h\,\mathrm{Mpc}^{-1}$, $R_u \simeq 1.0\,h^{-1}\,\mathrm{Mpc}$, so the $u$ term turns on near $k \simeq 1\,h\,\mathrm{Mpc}^{-1}$.

\textit{Dark-matter response.} The dark matter also responds to the ejection. When mass leaves a halo slowly, the orbits of the remaining matter expand~\citep{Navarro_1996}, since $rM({<}\,r)$ is conserved on circular orbits~\citep{Blumenthal_1986}. 
Hence, the more baryons a halo loses, the farther its dark matter relaxes.

\textit{Core radius.} Feedback also rearranges the gas that stays in the halo. The gas entropy $K = k_BT\,n_e^{-2/3}$ measures how hard the gas resists compression. 
Gravitational structure formation alone gives a baseline profile $K \propto r^{1.1}$~\citep{Voit_2005}, and feedback adds an entropy floor $K_0 \propto \epsilon$. 
Inside the radius at which the floor equals the baseline, the gas has uniform entropy and therefore a flat density core, of radius $R_\mathrm{core} \propto K_0^{1/1.1} \propto \epsilon^{0.91}$.
By the retention law, $\epsilon \propto (1-q)/q$, which is proportional to $D$ for weak feedback; hence, $R_\mathrm{core} \propto D^{0.91}$. 
Alternatively, if feedback clears the gas from the center outward until the cleared mass equals the deficit, an inner profile $\rho \propto r^{-\gamma}$ gives $R_\mathrm{core} \propto D^{1/(3-\gamma)}$. 
Both arguments give a radius that grows almost linearly with the deficit, as $D^{0.91}$ or $D^{1/(3-\gamma)}$. Neither fixes the exponent $3/4$ of $R_x = \tilde{D}^{3/4}/k_1$, which the agents chose; it corresponds to $\gamma = 5/3$ in the second argument. Its window, $x^2/(1 + x^6)^{1/3}$, rises as $x^2$ and saturates at unity as $W$ does, but it turns over more sharply. It matches the window of a Gaussian profile, $1 - e^{-(1.18x)^2}$, to within 0.05 at every $x$; the ejected gas of baryonification has a Gaussian profile~\citep{Schneider_2015}.
We marginalize $k_1$ per box. When we fit $\{k_1, E, A\}$ to each held-out box without a prior (App.~\ref{app:vanDaalen&BCemu_comparison}), the displaced mass reaches a median root-mean-square radius $\sqrt{6}R_x$ of 0.3--0.5$\,h^{-1}$\,Mpc in IllustrisTNG, Astrid and Swift-EAGLE, comparable to $R_\mathrm{200c}$, and $4.5\,h^{-1}$\,Mpc in SIMBA.

\textit{Condensation.} Star formation enters the grammar as an inward displacement. The halo baryon fraction $f_b$ counts gas and stars alike, so $D$ counts only the baryons that left $R_\mathrm{200c}$.
Inside the halo, star formation moves gas inward to the central galaxy, which enhances the power, whereas feedback heats the remaining gas and moves it outward, which suppresses it.
An inward displacement is a term $+c\,f_b\,W(kR_\mathrm{cond})$, which moves a share $c$ of the retained baryons from a profile of radius $R_\mathrm{cond}$ into the center; an outward displacement has the opposite sign.
Both terms scale with $f_b$, so the features distinguish them only through their radii, and a single term proportional to $f_b$ measures the net of the two.
Fixing the condensed share $c$ from data would require a stellar mass fraction.
The rank~1 equation contains no separate inward term. Its only term proportional to a baryon fraction, $E\,\fcosmic$, is negative at the fold mean of every fold. When we fit the rank~1 equation to each box without a prior (App.~\ref{app:vanDaalen&BCemu_comparison}), however, $E$ turns positive in 3--22\% of the boxes of each suite; the rank~1 equation therefore carries condensation in the sign of $E$.

\textit{Tests of the toy model.} We test two variants of the toy model against the rank~1 equation, as in Sec.~\ref{subsec:toy_model}. A near rearrangement with the window $W$, which starts at $k^2$, in place of $W_4$, stays within the LSST error in only 76\% of the boxes. 
A bounded reach $R_\mathrm{ej}\propto(1-q)^{1/2}$, which stays finite as $q\rightarrow 0$, in place of the retention law, stays within it in 74\% of the boxes and in 48\% of those with $q<0.35$. 
When we fit $\{k_1, E, A\}$ to each box without a prior, as in App.~\ref{app:vanDaalen&BCemu_comparison}, the toy model predicts correctly whether $\mathcal{S}$ turns positive in some bin in 73--98\% of the boxes of each suite, and the rank~1 equation in 71--97\%; both do better than a model that never predicts $\mathcal{S} > 0$, except the rank~1 equation in Swift-EAGLE.

\section{Cost of the agentic search}\label{app:loop_cost}
The search that produced the 65 agent equations ran for 17~hours of wall time. Its agents wrote 1.2~million output tokens and read 121~million input tokens, most of them from the prompt cache; at the list prices of the Claude API, the search costs about \$150. Scoring took about 4 of the 17~hours, and the agents spent the rest proposing, testing and comparing equations. No submitted equation failed the physical requirements of Sec.~\ref{subsec:agentic_loop}, because the agents could test the requirements before submitting. We ran the search once with the final scoring rule, so we do not measure how much the selected equation changes between runs; at this cost, a few repeated runs are affordable, and we leave them to future work.

\section{Code and data availability}\label{app:code}
The code, agent prompts and search notebook are at \url{https://github.com/chinmayAmbasht/marginalizing-subgrid-astrophysics-in-cosmology}.

\bibliography{bibliography_oja}

\end{document}